\documentclass[12pt,a4paper]{article}

\usepackage[utf8]{inputenc}
\usepackage{amsmath,amssymb,amsthm}
\usepackage{graphicx}
\usepackage{pgfplots}
\usepackage{hyperref}
\usepackage{romannum}
\usepackage{siunitx}
\usepackage{enumerate}

\AtBeginDocument{\pagenumbering{arabic}}

\pgfplotsset{compat=1.18}

\DeclareMathOperator{\dd}{d}
\DeclareMathOperator{\Tr}{Tr}
\DeclareMathOperator{\SR}{SR}
\DeclareMathOperator{\SoftCosine}{SoftCosine}

\newtheorem{theorem}{Theorem}
\newtheorem{lemma}[theorem]{Lemma}
\newtheorem{corollary}[theorem]{Corollary}
\theoremstyle{remark}
\newtheorem{remark}[theorem]{Remark}

\theoremstyle{definition}

\title{A Hilbert space perspective on the virtue of complexity in return prediction}
\author{Philipp D\"orsek}
\date{December 2026}

\begin{document} 

\maketitle 

\begin{abstract}
    Recently, complex models have been applied successfully to return prediction and the construction of trading strategies, with the Sharpe ratio increasing with model complexity.
    Kelly, Malamud and Zhou (2024) analyse this \emph{virtue of complexity} through a sequence of finite-dimensional models, and empirically demonstrate the success of trading strategies based on random Fourier features.
    We show that their theoretical framework has structural limitations.
    It assumes stochastic coefficients independent of the signals, and a specific scaling of the coefficients and signals with the number of parameters.
    We prove that, with an additional linear nesting condition, the systematic components of the finite-dimensional models cannot converge in probability, putting in doubt their interpretation as increasingly rich approximations of a true returns model.
    When we assume an infinite-dimensional model consistent with random feature and kernel methods, we prove that the Sharpe ratios of timing strategies based on ridge regression approximations converge in probability to the supremum of the Sharpe ratios of all linear timing strategies with coefficients in any space over which we minimise in the ridge regression.
    The result is exact for Gaussian signals and asymptotic in the low signal-to-noise ratio limit.
    In line with the standard theory of Tikhonov regularisation, and in contrast to the non-vanishing shrinkage of Kelly, Malamud and Zhou (2024), we require the shrinkage to vanish sufficiently slowly as the sample and parameter counts go to infinity, and the parameter count can grow arbitrarily quickly in the sample count.
    Numerical experiments support our theoretical results.
\end{abstract}

\section{Introduction}
A classical problem in quantitative finance is forecasting the return of financial assets based on observed signals.
If $R$ denotes the return and $S$ the signals, this leads to considering the conditional expectation of $R$ given $S$, which in turn inspires a model of the form
\begin{equation}
    \label{eq:basic-return-forecasting-relationship}
    R=\beta(S)+\epsilon,
\end{equation}
where $\beta(S)=\mathbb{E}[R|S]$ and $\epsilon$ is assumed to be independent of $S$.
Such models have been widely analysed (see, e.g., \cite{Harvey2001,DrobetzHoechle2005,WelchGoyal2008}, and \cite{GuKellyXiu2020,DrobetzOtto2021,CakiciZaremba2024,CakiciFiebergMetkoZaremba2023} for related machine learning approaches).
In a practical implementation, this will require first choosing a functional form or discretisation for $\beta$, and then estimating this functional form using historical data.
This raises the question of how we should choose the number of parameters $P$ if we are given $T$ samples, where $P,T\in\mathbb{N}$.
If the discrete estimator is $\hat{\beta}_{T,P}$, then we would hope that $\hat{\beta}_{T,P_T}$ converges in some sense to $\beta$, provided that $(P_T)_{T\in\mathbb{N}}$ is suitably chosen, and results of this form are available from the functional linear regression literature (see, e.g., \cite{CaponnettoDeVito2007,HallHorowitz2007,Bach2024}).
When constructing trading strategies, it might be sufficient to have convergence not of $\beta$, but only of its projections (see \cite{Fallahgoul2025}), in order to control the Sharpe ratio and other metrics.
But even in that case, it seems natural to expect that if the construction of trading strategies relies on estimators of $\beta$, these estimators converge in some sense to $\beta$.

In the recent paper \cite{KellyMalamudZhou2024}, Kelly, Malamud and Zhou approach this problem by analysing the behaviour of the Sharpe ratio of timing strategies, where the position size is determined using the results of a ridge regression.
They consider a sequence of linear models with increasing number of parameters $P$,
\begin{equation}
    \label{eq:kmz-finite-dimensional-linear-model}
    R_P=\langle\beta_P, S_P\rangle+\epsilon,
\end{equation}
where $\beta_P$ and $S_P$ are independent and non-deterministic $\mathbb{R}^P$-valued random variables with $\mathbb{E}[\beta_P]=\mathbb{E}[S_P]=0$, the noise $\epsilon$ is mean zero and independent of $\beta_P$ and $S_P$, and $\langle\cdot,\cdot\rangle$ is the scalar product on $\mathbb{R}^P$.
In their trading strategy, only $P_1\le P$ parameters are fitted, and if $P_1<P$, the model is misspecified as it does not cover all the actual drivers.
We are particularly interested in the following three contributions of their paper:
\begin{enumerate}[I]
    \item \label{enum:kmz-virtue-of-complexity}
        They prove that the asymptotic Sharpe ratio of the timing strategy with optimal shrinkage is strictly monotonically increasing in $q:=\lim P_1/P$, where the asymptotic Sharpe ratio is obtained by letting $P_1$, $P$ and the number of samples $T$ go to infinity jointly with $P_1/P$ and $P/T$ converging to finite limits in $(0,1]$ and $(0,\infty)$, respectively.
        They call this phenomenon the \emph{virtue of complexity} (see \cite[Theorem~1]{KellyMalamudZhou2024}, which formulates the precise technical conditions).
    \item \label{enum:kmz-optimal-shrinkage}
        In their ridge regression formulation, they show that the optimal regression regularisation parameter (shrinkage) $z_*$ is strictly positive and increases with $c:=\lim P/T$.
        In particular, as $P$, $P_1$ and $T$ go to infinity with $c\in(0,\infty)$, the optimal shrinkage in the ridge regression does not decay to zero (see \cite[Propositions~3~and~6]{KellyMalamudZhou2024}).
    \item \label{enum:kmz-timing-strategy}
        They construct trading strategies inspired by their mathematical framework using the random Fourier feature methodology (see \cite{RahimiRecht2007}) applied to the data set from \cite{WelchGoyal2008}.
        They demonstrate empirically that the Sharpe ratio of timing strategies generally improves as the number of random Fourier features increases, in line with the strict monotonicity stated by their theoretical results.
        The numerical results confirm that the suggested approach can construct successful trading strategies (see \cite[Section~V]{KellyMalamudZhou2024}).
\end{enumerate}
The proofs of the theoretical results above (items~\ref{enum:kmz-virtue-of-complexity} and \ref{enum:kmz-optimal-shrinkage}) rely on random matrix theory to derive the asymptotic behaviour of the out-of-sample $R^2$ and Sharpe ratio.
The finite-dimensional models \eqref{eq:kmz-finite-dimensional-linear-model} are interpreted as random feature discretisations of \eqref{eq:basic-return-forecasting-relationship}.
However, \cite{KellyMalamudZhou2024} does not address whether there exists a limit in probability of the finite-dimensional models themselves.
Hence, \cite{KellyMalamudZhou2024} does not justify the implicit assumption that the finite-dimensional models are discretisations converging in probability to a model of the form \eqref{eq:basic-return-forecasting-relationship} (see \cite[p.~466]{KellyMalamudZhou2024}).

These results have led to a significant amount of further research by different authors.
For an overview, we refer to \cite{KellyMalamud2025}, where Kelly and Malamud analyse several of the follow-up papers.
Some focus on the numerical experiments and practical trading strategies from \cite{KellyMalamudZhou2024}.
In particular, \cite{Nagel2025} relates the ridgeless random Fourier feature methodology to kernel ridgeless regression and the resulting strategies to momentum strategies, and \cite{Buncic2026} argues that the numerical results are artefacts of implementation choices.
Others analyse the theoretical setup.
\cite{Fallahgoul2025} attempts to explain the virtue of complexity by the fact that projections of the true and unknown background model become better as the target space of the projection increases.
\cite{Salmon2026} relates the improvement of the Sharpe ratio as the degrees of freedom increase to the Monte Carlo approximation of integrals, and similarly \cite{CarteaShi2026} shows that a link between model complexity and performance arises mechanically when using random Fourier features.
\cite{BryzgalovaDickersonJulliard2026} demonstrates that the setup of \cite{KellyMalamudZhou2024} rules out pervasive factors and dominant state variables and hence ensures that complex models work better than simple ones by construction.

Our aim is to assess the results outlined in items~\ref{enum:kmz-virtue-of-complexity}, \ref{enum:kmz-optimal-shrinkage} and \ref{enum:kmz-timing-strategy} by investigating the existence of infinite-dimensional limits in probability of the finite-dimensional models considered in \cite{KellyMalamudZhou2024} and \cite{KellyMalamud2025}.
This is of interest for several reasons:
\begin{itemize}
    \item 
        \ref{enum:kmz-virtue-of-complexity} shows that using larger approximation spaces yields better results, so it is natural to ask whether it is possible to have the number of parameters grow superlinearly in the number of samples.
        The proofs in \cite{KellyMalamudZhou2024} rely on $\lim P/T\in(0,\infty)$, i.e., $P$ growing proportionally to $T$.
    \item 
        Starting with an infinite-dimensional model allows the use of techniques from functional linear regression and avoids conditions on the eigenvalue distribution of the covariance matrices of $S_P$ such as \cite[Assumption~3]{KellyMalamudZhou2024}.
    \item 
        Connecting the results of \cite{KellyMalamudZhou2024} to finite-dimensional approximations arising from functional linear regression might lead to additional insight into their behaviour.
\end{itemize}

When considering this question, multiple difficulties arise.
In functional linear regression and kernel methods, classical results (see \cite{CaponnettoDeVito2007,HallHorowitz2007,Bach2024}) always rely on the regularisation parameter going to zero as the number of samples increases.
This is at odds with \cite[Propositions~3~and~6]{KellyMalamudZhou2024}, where for $c>0$ the limit of the optimal shrinkage as the number of samples goes to infinity is strictly positive.
Also, \cite[Assumption~4]{KellyMalamudZhou2024} does not apply to random Fourier feature approaches.
In random feature approaches to return prediction, the model has the same form as \eqref{eq:kmz-finite-dimensional-linear-model}, and it is plausible to assume that $\beta_P$ has i.i.d.~coordinates as we draw random frequencies.
However, $\beta_P$ and $S_P$ will not be independent, as each coordinate depends on the respective random frequency.

Based on these observations, we prove in Theorem~\ref{thm:no-convergence-in-probability} that in a class of finite-dimensional models consistent with the assumptions from \cite{KellyMalamudZhou2024}, the systematic component $\langle\beta_P,S_P\rangle$ of the finite-dimensional models cannot converge in probability as the dimension of the space increases.
If we assume that the noise converges in probability, e.g., if it is the same random variable for all $P$, the returns and hence the models as a whole cannot converge either.
This explains why the behaviour expected from functional linear regression does not apply: we cannot interpret the finite-dimensional models as approximations of a limiting infinite-dimensional model.
Under the nesting condition, the theoretical results from \cite{KellyMalamudZhou2024} hence only apply in high-dimensional, but strictly finite-dimensional, models.
In contrast, we expect that, for random Fourier feature approaches, the discretisations will converge in probability to a model of the form \eqref{eq:basic-return-forecasting-relationship}.
We also note that related results in the machine learning literature on benign overfitting in linear regression still apply as the space dimension goes to infinity.
For example, \cite{BartlettLongLugosiTsigler2020} is directly formulated in infinite-dimensional Hilbert spaces, and in \cite{TsiglerBartlett2023}, the bounds in the results do not degenerate as the space dimension increases.

In \cite{KellyMalamud2025}, Kelly and Malamud change the assumptions made in \cite{KellyMalamudZhou2024} and again derive the asymptotic behaviour of the Sharpe ratio of the return of timing strategies constructed using parameters obtained by ridge regression.
Crucially, in \cite[Appendix C]{KellyMalamud2025}, they do not force $\beta_P$ to be stochastic (in \cite{KellyMalamudZhou2024}, $\mathbb{E}[\beta_P]=0$, hence any deterministic $\beta_P$ is zero; see also \cite{BryzgalovaDickersonJulliard2026} regarding consequences of this assumption).
We refer to section~\ref{sec:well-defined-limit} for the full assumptions and results, but provide a short summary here.
We formulate an infinite-dimensional model
\begin{equation}
    R=\langle\beta,S\rangle+\epsilon,
\end{equation}
which can be motivated by taking the weak limit of the deterministic coefficients $\beta_P$ and the covariance matrices $\Psi_P$ of finite-dimensional models.
Here, $\beta\in H$ with $H$ a Hilbert space with scalar product $\langle\cdot,\cdot\rangle$, $S$ is a mean zero cylindrical random variable in $H$, and $\epsilon$ is square-integrable with mean zero and independent of $S$.

Let $V\subset H$ be a suitable subspace, which is necessary to handle the case where $S$ is not $H$-valued.
Let $(V_{P_T})_T$ be a monotonically increasing sequence of closed subspaces of $V$.
Denote by $\hat{\beta}_T$ the solution of the ridge regression with $T$ samples in $V_{P_T}$ and shrinkage $z_T>0$ decreasing with $\lim z_T=0$ and $\lim z_T^{-2}T^{-1}=0$.
We show that the Sharpe ratio of the timing strategy with position size $\langle\hat{\beta}_T,S\rangle$ converges in probability to the supremum of the Sharpe ratios of timing strategies of the form $\langle\gamma,S\rangle$ with $\gamma\in V_\infty$.
This optimality is exact for Gaussian signals and asymptotic in the low signal-to-noise ratio limit (see Corollaries~\ref{cor:ridge-Sharpe-optimality-Gaussian} and \ref{cor:ridge-Sharpe-optimality-low-snr}).
These results only depend on $V_\infty=\bigcup_T V_{P_T}$ and not on how quickly $P_T$ goes to infinity.
This aligns with the observation from \cite{Fallahgoul2025} that machine learning models succeed in quantitative finance by learning projections, as the limit of $\hat{\beta}_T$, if it exists in $V_\infty$, can be understood as a projection of $\beta$ onto $V_\infty$ with respect to the $\Psi$-seminorm, where $\Psi$ is the covariance operator of $S$.

Our results relate to the insights from \cite{KellyMalamudZhou2024} as follows:
\begin{description}
    \item[Regarding \ref{enum:kmz-virtue-of-complexity}]: 
        When we approximate an infinite-dimensional true model, we obtain a \emph{virtue of complexity} as a natural and simple principle: the limiting Sharpe ratio can only improve as $V_\infty$ increases.
        Moreover, the number of parameters can grow not only proportionally, but arbitrarily fast as a function of the number of samples.
    \item[Regarding \ref{enum:kmz-optimal-shrinkage}]:
        In \cite[Propositions~3~and~6]{KellyMalamudZhou2024}, the optimal shrinkage $z_*$ is shown to be strictly positive, to stay positive as $P$, $P_1$ and $T$ go to infinity, and to increase with $c:=\lim P/T$.
        This raises the question of whether there is a general principle of non-vanishing shrinkage as model complexity increases.
        We show that this is a property of the particular theoretical setting of \cite{KellyMalamudZhou2024}.
        Their setting, together with the assumption that the models are nested, implies the non-existence of a limit in probability of the systematic components (see Theorem~\ref{thm:no-convergence-in-probability}).
        In contrast, when starting with an infinite-dimensional model, shrinkage decaying to zero sufficiently slowly suffices to recover the optimal Sharpe ratio in the limit.
        In our numerical experiments (see section~\ref{sec:numerical-experiments}), positive shrinkage appears optimal for finite sample sizes, but in the limit, the optimal Sharpe ratio is obtained if the shrinkage decays to zero sufficiently slowly.
        This is in line with expectations, as we want to remove the bias induced by the shrinkage as the sample size increases.
    \item[Regarding \ref{enum:kmz-timing-strategy}]: 
        The random Fourier feature experiments in \cite{KellyMalamudZhou2024} are not consistent with the assumptions of the theoretical setting of \cite{KellyMalamudZhou2024} that $\beta_P$ and $S_P$ are independent and that their variances scale at specific rates with respect to $P$.
        More importantly, we show in Theorem~\ref{thm:no-convergence-in-probability} that the assumptions from \cite{KellyMalamudZhou2024}, together with the condition that the finite-dimensional models are linearly nested, imply that the systematic components of the finite-dimensional models cannot converge in probability.
        In particular, they cannot converge in probability to the systematic component of a model of the form \eqref{eq:basic-return-forecasting-relationship}.
        This is in contrast to the following statement from \cite[p.~467]{KellyMalamudZhou2024}:
        \begin{quote}
            Intuitively, we expect (and later confirm empirically) that the random-feature methodology that we use in our empirical analysis satisfies Assumption 4.
        \end{quote}
\end{description}

This paper is organised as follows.
In section~\ref{sec:guaranteed-non-convergence}, we show that under a nesting condition, the systematic components of the model setup from \cite{KellyMalamudZhou2024} do not have a limit in probability as $P$ goes to infinity.
In section~\ref{sec:well-defined-limit}, we use the modified assumptions from \cite{KellyMalamud2025} to motivate an infinite-dimensional limit, and prove the optimality of a standard ridge regression approach from the functional linear regression literature in terms of approximation quality and Sharpe ratio.
In section~\ref{sec:numerical-experiments}, we present numerical experiments supporting our theoretical analysis, and review how the numerical experiments in \cite[Section~5]{KellyMalamud2025} align with our approach.
Finally, in section~\ref{sec:conclusions}, we conclude and provide suggestions for further research.

\section{Guaranteed non-convergence}
\label{sec:guaranteed-non-convergence}
In this section, we follow the assumptions in \cite{KellyMalamudZhou2024}.
We shall now demonstrate that the independence of the coefficients and the signals, together with a linear nesting as $P$ increases, imply that there cannot be a limit in probability.
Observe that such a linear nesting condition will be satisfied for random feature approaches if the random frequencies are nested.
\begin{theorem}
    \label{thm:no-convergence-in-probability}
    We consider the following setup on a single, fixed probability space.
    \begin{enumerate}
        \item \label{item:no-convergence-in-probability-assumption-Pd}
            Let $(P_d)_{d\in\mathbb{N}}$ be an increasing sequence of integers satisfying $\lim_{d\to\infty}P_d=\infty$.
        \item \label{item:no-convergence-in-probability-assumption-beta}
            For every $d$, $\beta_{P_d}$ is an $\mathbb{R}^{P_d}$-valued random variable with i.i.d.~entries with zero mean, variance $b_{*,P_d}P_d^{-1}$ and fourth moment bounded by $cP_d^{-1}$ with a constant $c$ independent of $d$, where $\lim_{d\to\infty}b_{*,P_d}\in(0,\infty)$.
        \item \label{item:no-convergence-in-probability-assumption-S}
            $S_{P_d}$ is an $\mathbb{R}^{P_d}$-valued random variable with zero mean, $\mathbb{E}[S_{P_d}S_{P_d}^T]=\Psi_{P_d}\in\mathbb{R}^{P_d\times P_d}$, and the fourth moment of the entries uniformly bounded by a constant $c$ independent of $d$.
        \item \label{item:no-convergence-in-probability-assumption-Psi}
            The operator norm of $\Psi_{P_d}$ satisfies $\lVert\Psi_{P_d}\rVert\le c$ for some constant $c$ independent of $d$, and $\lim_{d\to\infty}P_d^{-1}\Tr(\Psi_{P_d})\in(0,\infty)$, where $\Tr(\Psi_{P_d})$ is the trace of $\Psi_{P_d}$.
        \item \label{item:no-convergence-in-probability-assumption-nesting}
            For $d_1<d_2$, there exist matrices $A_{d_1;d_2}$ and $B_{d_1;d_2}$ in $\mathbb{R}^{P_{d_1}\times P_{d_2}}$ such that
            \begin{equation}
                \beta_{P_{d_1}}=A_{d_1;d_2}\beta_{P_{d_2}} \quad\text{and}\quad S_{P_{d_1}}=B_{d_1;d_2}S_{P_{d_2}}.
            \end{equation}
        \item \label{item:no-convergence-in-probability-assumption-independence}
            $(\beta_{P_d})_{d\in\mathbb{N}}$ and $(S_{P_d})_{d\in\mathbb{N}}$ are independent.
    \end{enumerate}
    Then, $\langle\beta_{P_d}, S_{P_d}\rangle$ cannot converge in probability, where $\langle\cdot,\cdot\rangle$ denotes the scalar product on $\mathbb{R}^{P_d}$.
\end{theorem}
\begin{remark}
    Let $\beta_{P_d}$ and $S_{P_d}$ satisfy the assumptions of Theorem~\ref{thm:no-convergence-in-probability} and model the financial returns of an asset as in \eqref{eq:kmz-finite-dimensional-linear-model}, i.e.,
    \begin{equation}
        R_{P_d}=\langle\beta_{P_d}, S_{P_d}\rangle+\epsilon,
    \end{equation}
    where $\epsilon$ does not depend on $P_d$.
    Then, the returns $R_{P_d}$ cannot converge in probability either.
    Hence, in particular, there is no model of the form \eqref{eq:basic-return-forecasting-relationship} whose return is the limit in probability of the returns of the finite-dimensional models.
\end{remark}
\begin{remark}
    The assumption of a joint probability space and the nesting condition \ref{item:no-convergence-in-probability-assumption-nesting} are the only assumptions that are not automatically satisfied in the setting from \cite{KellyMalamudZhou2024}.
    In item~\ref{item:no-convergence-in-probability-assumption-beta}, we only require that the fourth moment of the entries of $\beta_{P_d}$ has an upper bound proportional to $P_d^{-1}$, whereas they assume $P_d^{-2}$, so our assumption is even weaker than theirs.
    The condition on the fourth moment of the entries of $S_{P_d}$ in item~\ref{item:no-convergence-in-probability-assumption-S} follows in the setup of \cite[Assumptions~2 and 3]{KellyMalamudZhou2024}, as those imply
    \begin{equation}
        \mathbb{E}[S_{P_d,j}^4] \le c\lVert\Psi_{P_d}\rVert^2,
    \end{equation}
    where $c$ bounds the fourth moments of the entries of $X_{P_d}$ uniformly in $d$ and $\lVert\Psi_{P_d}\rVert$ is the operator norm of $\Psi_{P_d}$, which is uniformly bounded by \cite[Assumption 3]{KellyMalamudZhou2024}.
    The assumption $\psi_{*,1}:=\lim_{d\to\infty}P_d^{-1}\Tr(\Psi_{P_d})\in(0,\infty)$ in item~\ref{item:no-convergence-in-probability-assumption-Psi} is made implicitly, as \cite[Proposition~1]{KellyMalamudZhou2024} uses $\psi_{*,1}^{-1}$.
    Our remaining assumptions also follow from the assumptions from \cite{KellyMalamudZhou2024}.
\end{remark}
\begin{remark}
    Observe that
    \begin{alignat}{2}
        \label{eq:beta-S-squared-mean}
        \mathbb{E}[\langle\beta_{P_d}, S_{P_d}\rangle^2]
        =\Tr(\mathbb{E}[\beta_{P_d}\beta_{P_d}^T]\mathbb{E}[S_{P_d} S_{P_d}^T])
        =b_{*,P_d}P_d^{-1}\Tr(\Psi_{P_d}),
    \end{alignat}
    which by assumption converges to a value in $(0,\infty)$.
    Hence, we cannot obtain convergence of $\langle\beta_{P_d}, S_{P_d}\rangle$ to a non-trivial limit by scaling it with a sequence $c_d$ converging to zero or infinity, as this would make the variance of $\langle\beta_{P_d}, S_{P_d}\rangle$ zero or infinite.
\end{remark}
\begin{remark}
    \label{rem:random-features}
    Theorem~\ref{thm:no-convergence-in-probability} is not a contradiction to random feature approaches, which were introduced in \cite{RahimiRecht2007}.
    It does not apply to them as there the coefficients $\beta$ and signals $S$ are not independent.
    Only the observed signals $(S_t)_{t=1,\dots,T}$ are independent, conditional on the coefficients $\beta$.

    This can be seen as follows (see \cite{Bach2017}).
    Given a probability space $(\mathcal{X},\nu)$, assume that we have the nonlinear model
    \begin{equation}
        \label{eq:nonlinear-RKHS}
        R_{t+1}=\beta(\xi_t)+\epsilon_{t+1},
    \end{equation}
    where $\beta\colon\mathcal{X}\to\mathbb{R}$ is measurable, $(\xi_t)_{t=1,\dots,T}$ are i.i.d.~and distributed according to $\nu$, and $(\epsilon_{t+1})_{t=1,\dots,T}$ are i.i.d.~Gaussian with mean zero and variance $\sigma^2$.
    We shall fix $t$ and suppress this index below to improve readability.

    Let $(\mathcal{Y},\kappa)$ be another probability space, and $\varphi\colon\mathcal{Y}\times\mathcal{X}\to\mathbb{R}$ a measurable function.
    Then, the random features are obtained by first drawing $P$ i.i.d.~elements $(y_j)_{j=1,\dots,P}$ of $\mathcal{Y}$ distributed according to $\kappa$, and then mapping $\mathcal{X}$ to $\mathbb{R}^P$ via 
    \begin{equation}
        x\mapsto (P^{-1/2}\varphi(y_j,x))_{j=1,\dots,P}.
    \end{equation}
    Setting $S_P:=(P^{-1/2}\varphi(y_j,\xi))_{j=1,\dots,P}$ for $\xi$ distributed according to $\nu$, the linear random feature discretisation of the nonlinear model \eqref{eq:nonlinear-RKHS} reads
    \begin{equation}
        \label{eq:random-feature-discretisation}
        R_P=\langle\beta_P,S_P\rangle+\epsilon,
    \end{equation}
    where the coefficients $\beta_P$ are not uniquely determined.
    
    Following \cite{RahimiRecht2008Allerton,RahimiRecht2008NIPS,Bach2017}, assume that $\beta$ can be represented by the integral
    \begin{equation}
        \beta(x) = \int_{\mathcal{Y}} g(y)\varphi(y,x)\dd\kappa(y),
    \end{equation}
    where $g\colon\mathcal{Y}\to\mathbb{R}$ is a measurable function satisfying suitable moment conditions.
    A Monte Carlo approximation of this integral yields
    \begin{equation}
        \label{eq:random-features-monte-carlo-integration}
        \beta(x) \approx \frac{1}{P}\cdot\sum_{j=1}^{P}g(y_j)\varphi(y_j,x).
    \end{equation}
    This corresponds to the discretisation \eqref{eq:random-feature-discretisation} with $\beta_P=(P^{-1/2}g(y_j))_{j=1,\dots,P}$.
    For coordinate $j$, we therefore have 
    \begin{equation}
        \beta_{P,j}=P^{-1/2}g(y_j) \quad\text{and}\quad S_{P,j}=P^{-1/2}\varphi(y_j,\xi),
    \end{equation}
    and it is clear that for general $g$ and $\varphi$, these will be dependent as they both depend on $y_j$.
    We expect that $\beta_P$ and $S_P$ are dependent also for other choices of $\beta_P$.

    Further, while the coordinates of $\beta_P$ will be i.i.d.~with variance proportional to $P^{-1}$, the covariance matrix $\Psi_P$ of $S_P$, which we understand conditionally on $y_1,\dots,y_P$, satisfies
    \begin{alignat}{2}
        \Tr\Psi_P
        &=\Tr\mathbb{E}[S_P S_P^T|y_1,\dots,y_P]
        =\mathbb{E}[S_P^T S_P|y_1,\dots,y_P] \notag \\
        &=P^{-1}\sum_{j=1}^{P}\mathbb{E}[\varphi(y_j,\xi)^2|y_j],
    \end{alignat}
    and if $\varphi$ is square-integrable with respect to the product measure $\kappa\otimes\nu$, the strong law of large numbers yields
    \begin{equation}
        \lim_{P\to\infty}\Tr\Psi_P=\mathbb{E}[\varphi(\eta,\xi)^2] \quad\text{almost surely},
    \end{equation}
    where $\eta$ is distributed according to $\kappa$ and independent of $\xi$.
    This implies $\lim_{P\to\infty}P^{-1}\Tr\Psi_P=0$.
    As we have ensured the scaling of the variance of $\beta_P$ to align with the assumptions of Theorem~\ref{thm:no-convergence-in-probability}, we cannot choose a different scaling of $S_P$ to obtain a different limit for $P^{-1}\Tr\Psi_P$ while preserving \eqref{eq:random-features-monte-carlo-integration}.

    Checking the conditions of Theorem~\ref{thm:no-convergence-in-probability}, we observe, if we assume in addition $\mathbb{E}[g(\eta)]=0$, $\mathbb{E}[g(\eta)^2]>0$, $\mathbb{E}[g(\eta)^4]<\infty$ and $\mathbb{E}[\varphi(\eta,\xi)^4]<\infty$:
    \begin{itemize}
        \item item~\ref{item:no-convergence-in-probability-assumption-beta} is satisfied with $b_{*,P}=\mathbb{E}[g(\eta)^2]$;
        \item item~\ref{item:no-convergence-in-probability-assumption-S} is partially satisfied: conditional on $y_1,\dots,y_P$, $S_P$ has the required moment bounds, but its mean is not zero and cannot be made zero;
        \item item~\ref{item:no-convergence-in-probability-assumption-Psi} is not satisfied (the trace stays bounded, hence decays to zero when scaled by $P^{-1}$);
        \item item~\ref{item:no-convergence-in-probability-assumption-nesting} is satisfied when using the Monte Carlo approach and refining by adding more random features; and
        \item item~\ref{item:no-convergence-in-probability-assumption-independence} is not satisfied ($\beta_P$ and $S_P$ are not independent).
    \end{itemize}
    Hence, random feature discretisations do not satisfy the assumptions of \cite{KellyMalamudZhou2024}:
    \begin{itemize}
        \item the trace of the covariance matrix of the signals scaled by $P^{-1}$ decays to zero as $P$ goes to infinity, in contrast to \cite[Assumption~3]{KellyMalamudZhou2024} together with the implicit assumption $\psi_{*,1}>0$ in \cite[Proposition~1]{KellyMalamudZhou2024}; and 
        \item $\beta_P$ and $S_P$ are not independent as required in \cite[Assumption~4]{KellyMalamudZhou2024}.
    \end{itemize}
    This also relates to the observations from \cite{CarteaShi2026,Salmon2026}, which connect the virtue of complexity with the Monte Carlo approximation implicit in random feature methodologies.
\end{remark}
\begin{proof}[Proof of Theorem~{{\ref{thm:no-convergence-in-probability}}}]
    We follow an approach similar to that used to show the non-convergence of the rescaled sample average, see, e.g., \cite[Exercise~2.2.1]{Tao2023}.

    Assume that $Z_d:=\langle\beta_{P_d}, S_{P_d}\rangle$ converges in probability.
    
    Observe that
    \begin{alignat}{2}
        \mathbb{E}[\langle\beta_{P_d}, S_{P_d}\rangle^4]
        =&\sum_{i,j,k,l=1}^{P_d}\mathbb{E}[\beta_{P_d,i}\beta_{P_d,j}\beta_{P_d,k}\beta_{P_d,l}]\mathbb{E}[S_{P_d,i}S_{P_d,j}S_{P_d,k}S_{P_d,l}] \notag \\
        =&\sum_{i=1}^{P_d}\mathbb{E}[\beta_{P_d,i}^4]\mathbb{E}[S_{P_d,i}^4] \notag \\
         &+ 6\sum_{i=1}^{P_d}\sum_{j=i+1}^{P_d}\mathbb{E}[\beta_{P_d,i}^2\beta_{P_d,j}^2]\mathbb{E}[S_{P_d,i}^2S_{P_d,j}^2].
    \end{alignat}
    The first term is bounded by a constant due to the assumptions on $\beta_{P_d}$ and $S_{P_d}$.
    For the second term, by the independence of $\beta_{P_d,i}$ and $\beta_{P_d,j}$ and the Cauchy-Schwarz inequality,
    \begin{alignat}{2}
        \sum_{i=1}^{P_d}\sum_{j=i+1}^{P_d} & \mathbb{E}[\beta_{P_d,i}^2\beta_{P_d,j}^2]\mathbb{E}[S_{P_d,i}^2S_{P_d,j}^2] \notag \\
        &=b_{*,P_d}^2P_d^{-2}\sum_{i=1}^{P_d}\sum_{j=i+1}^{P_d}\mathbb{E}[S_{P_d,i}^2S_{P_d,j}^2] \notag \\
        &\le b_{*,P_d}^2P_d^{-2}\sum_{i=1}^{P_d}\sum_{j=i+1}^{P_d}\mathbb{E}[S_{P_d,i}^4]^{1/2}\mathbb{E}[S_{P_d,j}^4]^{1/2},
    \end{alignat}
    which is also bounded by our assumptions.
    
    Hence, $\mathbb{E}[Z_d^4]$ is bounded independently of $d$ and $Z_d^2$ is uniformly integrable, and by the Vitali convergence theorem, $Z_d$ also converges in $L^2$.
    It follows that $Z_d$ is an $L^2$ Cauchy sequence, and thus
    \begin{equation}
        \label{eq:cauchy-sequence}
        \lim_{d_1,d_2\to\infty}\mathbb{E}[(Z_{d_1}-Z_{d_2})^2] = 0.
    \end{equation}

    Note that by \eqref{eq:beta-S-squared-mean}, 
    \begin{equation}
        K:=\lim_{d\to\infty}\mathbb{E}[Z_d^2]
        =\lim_{d\to\infty}b_{*,P_d}P_d^{-1}\Tr(\Psi_{P_d})
        \in(0,\infty).
    \end{equation}
    Hence, \eqref{eq:cauchy-sequence} implies
    \begin{equation}
        \label{eq:cauchy-sequence-covariance}
        \lim_{d_1,d_2\to\infty}\mathbb{E}[Z_{d_1}Z_{d_2}] = K.
    \end{equation}
    Without loss of generality, let $d_1<d_2$, and assume that $d_1$ is large enough so that $b_{*,P_d}\in[c_1,c_2]$ for all $d\ge d_1$ with some constants $c_1,c_2>0$.
    By the independence of $\beta_{P_{d_2}}$ and $S_{P_{d_2}}$,
    \begin{alignat}{2}
        \mathbb{E}[Z_{d_1}Z_{d_2}]
        &=\mathbb{E}[\beta_{P_{d_1}}^T S_{P_{d_1}}\cdot\beta_{P_{d_2}}^T S_{P_{d_2}}] \notag \\
        &=\mathbb{E}[\beta_{P_{d_2}}^T A_{d_1;d_2}^T B_{d_1;d_2}S_{P_{d_2}} S_{P_{d_2}}^T\beta_{P_{d_2}}] \notag \\
        &=\Tr\left(\mathbb{E}[\beta_{P_{d_2}}\beta_{P_{d_2}}^T] A_{d_1;d_2}^T B_{d_1;d_2}\mathbb{E}[S_{P_{d_2}} S_{P_{d_2}}^T]\right) \notag \\
        &=b_{*,P_{d_2}}P_{d_2}^{-1}\Tr(A_{d_1;d_2}^T B_{d_1;d_2}\Psi_{P_{d_2}}) \notag \\
        &=b_{*,P_{d_2}}P_{d_2}^{-1}\Tr((A_{d_1;d_2}\Psi_{P_{d_2}}^{1/2})^T B_{d_1;d_2}\Psi_{P_{d_2}}^{1/2}),
    \end{alignat}
    where $\Psi_{P_{d_2}}^{1/2}$ is the symmetric matrix square root of $\Psi_{P_{d_2}}$.
    By the Cauchy-Schwarz inequality for the Frobenius norm,
    \begin{alignat}{2}
        \Tr((A_{d_1;d_2}\Psi_{P_{d_2}}^{1/2})^T &B_{d_1;d_2}\Psi_{P_{d_2}}^{1/2}) \notag \\
        &\le\sqrt{\Tr(A_{d_1;d_2}\Psi_{P_{d_2}} A_{d_1;d_2}^T)\Tr(B_{d_1;d_2}\Psi_{P_{d_2}} B_{d_1;d_2}^T)}.
    \end{alignat}
    As $A_{d_1;d_2}^T A_{d_1;d_2}$ is symmetric and positive semidefinite, by the H\"older inequality,
    \begin{alignat}{2}
        \Tr(A_{d_1;d_2}\Psi_{P_{d_2}} A_{d_1;d_2}^T)
        &=\Tr(A_{d_1;d_2}^T A_{d_1;d_2}\Psi_{P_{d_2}})
        &\le \Tr(A_{d_1;d_2}^T A_{d_1;d_2})\lVert\Psi_{P_{d_2}}\rVert \notag \\
        &=\Tr(A_{d_1;d_2} A_{d_1;d_2}^T)\lVert\Psi_{P_{d_2}}\rVert \notag \\
        &\le c\Tr(A_{d_1;d_2} A_{d_1;d_2}^T),
    \end{alignat}
    where we used that $\lVert\Psi_{P_{d_2}}\rVert\le c$ for some constant $c$ by assumption.
    Further,
    \begin{alignat}{2}
        A_{d_1;d_2} A_{d_1;d_2}^T 
        &= b_{*,P_{d_2}}^{-1}P_{d_2}\mathbb{E}[A_{d_1;d_2}\beta_{P_{d_2}} \beta_{P_{d_2}}^T A_{d_1;d_2}^T]
         = b_{*,P_{d_2}}^{-1}P_{d_2}\mathbb{E}[\beta_{P_{d_1}}\beta_{P_{d_1}}^T] \notag \\
        &= b_{*,P_{d_1}}b_{*,P_{d_2}}^{-1}P_{d_2} P_{d_1}^{-1} I_{P_{d_1}}
    \end{alignat}
    and
    \begin{alignat}{2}
        B_{d_1;d_2}\Psi_{P_{d_2}} B_{d_1;d_2}^T
        &= \mathbb{E}[B_{d_1;d_2}S_{P_{d_2}} S_{P_{d_2}}^T B_{d_1;d_2}]
        = \mathbb{E}[S_{P_{d_1}} S_{P_{d_1}}^T]
        = \Psi_{P_{d_1}}.
    \end{alignat}
    Together with 
    \begin{equation}
        \Tr(\Psi_{P_{d_1}})\le P_{d_1}\lVert\Psi_{P_{d_1}}\rVert\le c P_{d_1},
    \end{equation}
    this yields
    \begin{alignat}{2}
        \sqrt{\Tr(A_{d_1;d_2}\Psi_{P_{d_2}} A_{d_1;d_2}^T)\Tr(B_{d_1;d_2}\Psi_{P_{d_2}} B_{d_1;d_2}^T)} \le c(P_{d_1} P_{d_2})^{1/2}.
    \end{alignat}
    Altogether,
    \begin{alignat}{2}
        \label{eq:Zd1-Zd2-bound}
        \mathbb{E}[Z_{d_1}Z_{d_2}]
        \le c P_{d_1}^{1/2} P_{d_2}^{-1/2}.
    \end{alignat}
    As the right hand side of \eqref{eq:Zd1-Zd2-bound} converges to $0$ as $d_2\to\infty$ for every $d_1$, and $K>0$, it is impossible for \eqref{eq:cauchy-sequence-covariance} to be satisfied.
\end{proof}

\section{Well-defined limit and convergence properties}
\label{sec:well-defined-limit}
In \cite[Appendix C]{KellyMalamud2025}, Kelly and Malamud change the assumptions made in \cite{KellyMalamudZhou2024} and again derive the asymptotic behaviour of the first and second moments of timing strategies based on ridge regression estimators.
In particular, they allow the coefficients to be deterministic and hence drop the assumption that $\beta$ and $S$ are both stochastic and independent, which is the cause of the behaviour in Theorem~\ref{thm:no-convergence-in-probability}.

We shall now formulate an infinite-dimensional model inspired by a sequence of finite-dimensional models covering the setup in \cite[Appendix C]{KellyMalamud2025}.
Let $H$ be a separable Hilbert space with scalar product $\langle\cdot,\cdot\rangle$ and norm $\lVert\cdot\rVert$.
For $P\in\mathbb{N}$, consider the model
\begin{equation}
    \label{eq:model-sequence}
    R_P=\langle\beta_P,S_P\rangle+\epsilon,
\end{equation}
where $S_P$ is an $H$-valued random variable with covariance operator $\Psi_P\in L(H)$, $\beta_P\in H$, and the random variable $\epsilon$ with mean zero and variance $\sigma^2$, $\sigma>0$, is independent of $(S_P)_{P\in\mathbb{N}}$.
Here, $L(H)$ denotes the space of bounded linear operators on $H$.
Typically, $\Psi_P$ will be finite rank, but we do not have to make this assumption here.
Following \cite[Assumption~1]{KellyMalamud2025}, we shall assume that $\Psi_P$ are bounded uniformly in operator norm, and $\beta_P$ are bounded uniformly in $H$-norm.
Then, by the Banach-Alaoglu theorem and \cite[Exercise~VI.9.6]{DunfordSchwartz1988}, we can select a subsequence along which $\Psi_P$ converges in the weak operator topology to a symmetric operator $\Psi\in L(H)$, and $\beta_P$ converges in the weak topology to $\beta\in H$.

We cannot guarantee convergence of the model for $P$ going to infinity in this way, as $\Psi_P^{1/2}\beta_P$ does not have to converge in any sense even when restricting to a subsequence.
But we can directly define the infinite-dimensional model
\begin{equation}
    \label{eq:model-infinite-dimension}
    R=\langle\beta,S\rangle+\epsilon.
\end{equation}
Here, $S$ is a cylindrical random variable with mean zero and covariance operator $\Psi$, i.e.,
\begin{equation}
    \label{eq:cylindrical-random-variable-covariance-operator}
    \mathbb{E}[\langle S,v\rangle\langle S,w\rangle]=\langle\Psi v,w\rangle \quad\text{for all $v,w\in H$},
\end{equation}
and the random variable $\epsilon$ with mean zero and variance $\sigma^2$, $\sigma>0$, is independent of $S$.
Note that for general $\Psi$, $S\notin H$ almost surely, and to guarantee $S\in H$ almost surely, we have to assume that $\Psi$ is trace class, see \cite{Bogachev1998,Janson1997} for more details and the precise definition of $S$.
Still, \eqref{eq:model-infinite-dimension} has a well-defined meaning even if $\Psi$ is not trace class, as for $\beta\in H$, \eqref{eq:cylindrical-random-variable-covariance-operator} implies
\begin{equation}
    \mathbb{E}[\langle\beta,S\rangle^2]
    =\langle\Psi\beta,\beta\rangle,
\end{equation}
and hence $\langle\beta,S\rangle$ is a well-defined, real-valued and square-integrable random variable.
As $\Psi$ might not be trace class in applications, we shall not assume this and formulate results that also work in the general case $\Psi\in L(H)$.
From now on, we shall assume $\langle\Psi\beta,\beta\rangle\ne 0$, as otherwise \eqref{eq:model-infinite-dimension} has no systematic component that can be predicted.

\subsection{Sharpe ratio of timing strategy}
Given $\gamma\in H$, the timing strategy sets the position size to $\pi:=\langle\gamma,S\rangle$, hence its return is $\pi R$.
We define its (unnormalised) Sharpe ratio (see \cite{KellyMalamudZhou2024}) by
\begin{equation}
    \SR(\gamma)
    :=
    \frac{\mathbb{E}[\pi R]}{\sqrt{\mathbb{E}[(\pi R)^2]}}.
\end{equation}
By the definition of the covariance operator, the expected return is
\begin{equation}
    \mathbb{E}[\pi R]=\langle\Psi\beta,\gamma\rangle.
\end{equation}
Define the $\Psi$-scalar product by $\langle v,w\rangle_\Psi:=\langle\Psi v,w\rangle$ and the $\Psi$-seminorm by $\lvert v\rvert_\Psi:=\langle v,v\rangle_\Psi^{1/2}$.
Our aim is to relate maximising the Sharpe ratio to maximising the \emph{soft cosine similarity} (see \cite{SidorovGelbukhGomezAdornoPinto2014}) between $\beta$ and $\gamma$ in the $\Psi$-scalar product, which is defined by
\begin{equation}
    \SoftCosine_\Psi(\gamma,\delta)
    :=\frac{\langle\gamma,\delta\rangle_\Psi}{\lvert\gamma\rvert_\Psi\lvert\delta\rvert_\Psi}.
\end{equation}
We are unable to do this in the general case, but we can achieve this if $S$ is Gaussian (Lemma~\ref{lem:Sharpe-cosine-similarity-Gaussian}), or asymptotically in the low signal-to-noise ratio limit under an assumption on the fourth moment (Lemma~\ref{lem:Sharpe-cosine-similarity-low-snr}).

\begin{lemma}
    \label{lem:Sharpe-cosine-similarity-Gaussian}
    Let $\gamma\notin\ker\Psi$, and assume that $S$ is Gaussian.
    The Sharpe ratio of the timing strategy based on $\gamma$ satisfies
    \begin{equation}
        \SR(\gamma)=\frac{\langle\beta,\gamma\rangle_{\Psi}}{\sqrt{(\sigma^2+\lvert\beta\rvert_{\Psi}^2)\lvert\gamma\rvert_{\Psi}^2+2\langle\beta,\gamma\rangle_{\Psi}^2}}.
    \end{equation}
    In particular,
    \begin{equation}
        \SR(\gamma)=g(\SoftCosine_\Psi(\beta,\gamma)),
    \end{equation}
    where $g(\xi):=\frac{\xi}{\sqrt{u+2\xi^2}}$ with $u:=\frac{\sigma^2}{\lvert\beta\rvert_\Psi^2}+1$.
    Hence, as $g$ is strictly monotonically increasing, $\SR(\gamma)$ is strictly monotonically increasing in $\SoftCosine_\Psi(\beta,\gamma)$.
\end{lemma}
\begin{proof}
    By Isserlis' theorem, the second moment of $\pi R$ is
    \begin{alignat}{2}
        \mathbb{E}[(\pi R)^2]
        &=\mathbb{E}[(\langle\gamma,S\rangle\langle\beta,S\rangle+\epsilon\langle\gamma,S\rangle)^2] \notag \\
        &=\mathbb{E}[(\langle\gamma,S\rangle\langle\beta,S\rangle)^2]+\sigma^2\langle\Psi\gamma,\gamma\rangle \notag \\
        &=\langle\Psi\gamma,\gamma\rangle\langle\Psi\beta,\beta\rangle+2\langle\Psi\beta,\gamma\rangle^2+\sigma^2\langle\Psi\gamma,\gamma\rangle.
    \end{alignat}
    Thus, as $\gamma\notin\ker\Psi$, the (unnormalised) Sharpe ratio is
    \begin{alignat}{2}
        \SR(\gamma)
        &=\frac{\langle\Psi\beta,\gamma\rangle}{\sqrt{\langle\Psi\gamma,\gamma\rangle\langle\Psi\beta,\beta\rangle+2\langle\Psi\beta,\gamma\rangle^2+\sigma^2\langle\Psi\gamma,\gamma\rangle}} \notag \\
        &=\frac{\langle\beta,\gamma\rangle_\Psi}{\sqrt{(\sigma^2+\lvert\beta\rvert_\Psi^2)\lvert\gamma\rvert_\Psi^2+2\langle\beta,\gamma\rangle_\Psi^2}} \notag \\
        &=\frac{\SoftCosine_\Psi(\beta,\gamma)}{\sqrt{\frac{\sigma^2}{\lvert\beta\rvert_\Psi^2}+1+2\SoftCosine_\Psi(\beta,\gamma)^2}},
    \end{alignat}
    which yields the representation of $\SR(\gamma)$.
    The strict monotonicity is clear from the definition of $g$.
\end{proof}

\begin{lemma}
    \label{lem:Sharpe-cosine-similarity-low-snr}
    Let $\gamma\notin\ker\Psi$, and assume that $\beta=\zeta\beta_0$, where $\zeta>0$.
    Further, assume that there exists a constant $c$ such that
    \begin{equation}
        \label{eq:assumption-Sv-Sbeta0-squared-moment}
        \mathbb{E}[\langle S,v\rangle^2\langle S,\beta_0\rangle^2]\le c\lvert v\rvert_\Psi^2 \quad\text{for all $v\in H$.}
    \end{equation}

    Then,
    \begin{equation}
        \SR(\gamma)
        =\zeta\frac{\lvert\beta_0\rvert_\Psi}{\sigma}\SoftCosine_\Psi(\beta_0,\gamma)\left(1 + \zeta^2 h(\zeta,\gamma,\beta_0,\sigma)\right),
    \end{equation}
    where
    \begin{equation}
        h(\zeta,\gamma,\beta_0,\sigma) := \zeta^{-2}\left( \left(1+\zeta^2\sigma^{-2}\lvert\gamma\rvert_\Psi^{-2}\mathbb{E}[\langle S,\gamma\rangle^2\langle S,\beta_0\rangle^2]\right)^{-1/2} - 1 \right)
    \end{equation}
    and $(\zeta,\gamma)\mapsto h(\zeta,\gamma,\beta_0,\sigma)$ is uniformly bounded.

    Hence, $\zeta^{-1}\SR(\gamma)$ is linear and thus strictly monotonically increasing in $\SoftCosine_\Psi(\beta,\gamma)$ up to a term decaying like $\zeta^2$ uniformly in $\zeta$, $\gamma$, $\beta_0$ and $\sigma$.
\end{lemma}
\begin{proof}
    A direct calculation yields
    \begin{equation}
        \mathbb{E}[\pi R] = \zeta\langle\beta_0,\gamma\rangle_\Psi
    \end{equation}
    and
    \begin{alignat}{2}
        \mathbb{E}[(\pi R)^2]
        &=\mathbb{E}[\langle S,\gamma\rangle^2(\zeta\langle S,\beta_0\rangle+\epsilon)^2] \notag \\
        &=\sigma^2\lvert\gamma\rvert_\Psi^2 + \zeta^2\mathbb{E}[\langle S,\gamma\rangle^2\langle S,\beta_0\rangle^2].
    \end{alignat}
    Hence,
    \begin{alignat}{2}
        \SR(\gamma)
        &= \zeta\frac{\langle\beta_0,\gamma\rangle_\Psi}{\sqrt{\sigma^2\lvert\gamma\rvert_\Psi^2 + \zeta^2\mathbb{E}[\langle S,\gamma\rangle^2\langle S,\beta_0\rangle^2]}} \notag \\
        &= \zeta\frac{\lvert\beta_0\rvert_\Psi}{\sigma}\SoftCosine_\Psi(\beta_0,\gamma)\times \notag \\ 
        &\phantom{=} \times \left(1+\zeta^2\sigma^{-2}\lvert\gamma\rvert_\Psi^{-2}\mathbb{E}[\langle S,\gamma\rangle^2\langle S,\beta_0\rangle^2]\right)^{-1/2}.
    \end{alignat}
    Set $b:=\sigma^{-2}\lvert\gamma\rvert_\Psi^{-2}\mathbb{E}[\langle S,\gamma\rangle^2\langle S,\beta_0\rangle^2]$.
    Note that, as $b\zeta^2\ge 0$,
    \begin{alignat}{2}
        \lvert (1+b \zeta^2)^{-1/2}-1 \rvert
        &= \left\lvert \frac{1-\sqrt{1+b \zeta^2}}{\sqrt{1+b \zeta^2}} \right\rvert \notag \\
        &= \left\lvert \frac{b \zeta^2}{\sqrt{1+b \zeta^2}(1+\sqrt{1+b \zeta^2})} \right\rvert
        &\le \frac{b\zeta^2}{2}.
    \end{alignat}
    Assumption \eqref{eq:assumption-Sv-Sbeta0-squared-moment} yields
    \begin{equation}
        \mathbb{E}[\langle S,\gamma\rangle^2\langle S,\beta_0\rangle^2]
        \le c\lvert\gamma\rvert_\Psi^2,
    \end{equation}
    hence we have $b\le c\sigma^{-2}$.
    The claim follows by observing $\SoftCosine_\Psi(\beta,\gamma)=\SoftCosine_\Psi(\beta_0,\gamma)$.
\end{proof}

\subsection{Ridge regression}
Following \eqref{eq:model-infinite-dimension}, we assume that we observe $T$ samples, i.e., for $t=1,\dots,T$, we observe i.i.d.~copies $((S_t,R_{t+1}))_{t=1,\dots,T}$, where we assume the model
\begin{equation}
    R_{t+1}=\langle\beta,S_t\rangle+\epsilon_{t+1}.
\end{equation}
Here, the noise terms $(\epsilon_{t+1})_{t=1,\dots,T}$ are i.i.d.~mean zero with variance $\sigma^2$ and independent of the observations $(S_t)_{t=1,\dots,T}$.

It is natural to define ridge regression through the minimisation problem
\begin{equation}
    z\lVert\gamma\rVert^2+\frac{1}{T}\sum_{t=1}^{T}(R_{t+1}-\langle S_t,\gamma\rangle)^2\to\min!
\end{equation}
However, if $\Psi$ is not trace class, this is not well-defined, as then $S_t\notin H$ almost surely and we cannot choose a null set such that the sample covariance matrix is almost surely a bounded operator on $H$.
We shall therefore let $V$ be another Hilbert space with scalar product $\langle\cdot,\cdot\rangle_V$ and norm $\lVert\cdot\rVert_V$ that is continuously and densely embedded into $H$.
Further, we assume that $V$ is chosen such that the operator $C\in L(V)$ defined through
\begin{equation}
    \langle Cv,w\rangle_V=\langle\Psi v,w\rangle\quad\text{for all $v,w\in V$}
\end{equation}
is trace class.
With $V^*$ the dual space of $V$, $(V,H,V^*)$ is a Gelfand triple.
We denote the norm in $V^*$ by $\lVert\cdot\rVert_{V^*}$.
Observe that $S\in V^*$ almost surely as $\mathbb{E}\left[\lVert S\rVert_{V^*}^2\right]=\Tr C$.
If $v\in V$ and $\phi\in V^*$, we will also denote the dual pairing by $\langle v,\phi\rangle$ or $\langle \phi,v\rangle$ to simplify notation.
In case $\Psi$ is trace class as an operator on $H$, we can choose $V=H$ (whence $V^*=H$), but in the general case, $V$ has to be a proper subspace of $H$.

Then, we consider the stochastic minimisation problem
\begin{equation}
    \hat{J}_{T,z}(\gamma):=z\lVert\gamma\rVert_V^2+\frac{1}{T}\sum_{t=1}^{T}(R_{t+1}-\langle S_t,\gamma\rangle)^2\to\min!
\end{equation}
This is indeed almost surely well-defined and admits a unique minimiser over any closed subspace of $V$.

We shall require the two moment conditions
\begin{equation}
    \label{eq:assumption-S-Vstar-fourth-moment}
    \mathbb{E}[\lVert S\rVert_{V^*}^4]<\infty
\end{equation}
and
\begin{equation}
    \label{eq:assumption-S-beta-fourth-moment}
    \mathbb{E}[\langle\beta,S\rangle^4]<\infty.
\end{equation}
Our main result is the following, which establishes the optimality of very general approximation methods in terms of the distance in the $\Psi$-seminorm.
\begin{theorem}
    \label{thm:ridge-Psi-norm-subspace-convergence}
    Assume that $S$ and $\beta$ satisfy the moment conditions \eqref{eq:assumption-S-Vstar-fourth-moment} and \eqref{eq:assumption-S-beta-fourth-moment}.
    Let $(V_P)_{P\in\mathbb{N}}$ be an increasing sequence of closed subspaces of $V$.
    Denote the minimiser of $\hat{J}_{T,z}$ over $V_P$ by $\hat{\beta}_{T,z,P}$.

    Let $(P_T)_T\subset\mathbb{N}$ be an increasing sequence with $\lim_{T\to\infty}P_T=\infty$, and $(z_T)_T\subset(0,\infty)$ be a decreasing sequence satisfying $\lim_{T\to\infty}z_T=0$ and $\lim_{T\to\infty}z_T^{-2} T^{-1}=0$.
    Set $V_\infty:=\bigcup_{P} V_P=\bigcup_{T}V_{P_T}$.

    Then,
    \begin{equation}
        \label{eq:ridge-Psi-norm-subspace-convergence}
        \lim_{T\to\infty}\mathbb{E}[\lvert\hat{\beta}_{T,z_T,P_T}-\beta\rvert_\Psi^2]=\inf_{\gamma\in V_\infty}\lvert\gamma-\beta\rvert_\Psi^2.
    \end{equation}

    Further, $\lvert\hat{\beta}_{T,z_T,P_T}-\beta\rvert_\Psi^2$ converges in $L^1$ to $\inf_{\gamma\in V_\infty}\lvert\gamma-\beta\rvert_\Psi^2$.
\end{theorem}
\begin{remark}
    It is not surprising that we can obtain a result such as Theorem~\ref{thm:ridge-Psi-norm-subspace-convergence}.
    It is in line with standard results for Tikhonov-regularised problems, see \cite{EnglHankeNeubauer1996,LuPereverzev2013} for a general overview, and \cite{CaponnettoDeVito2007,HallHorowitz2007,YuanCai2010,ChakrabortyPanaretos2019,Bach2024} for results in functional linear regression and kernel ridge regression that also analyse the optimality of such an approach.
    In particular, Propositions~7.6 and~7.8 in \cite{Bach2024} are very similar to our results, but assume that the support of $S$ is bounded in $V^*$.
    At the same time, there are some peculiarities of our setup:
    \begin{enumerate}
        \item We formulate the problem as linear regression, in line with \cite{KellyMalamudZhou2024,KellyMalamud2025}.
        \item We handle the full discretisation (including space discretisation) of the problem.
        \item We do not assume that $V_\infty$ is dense in $V$ or $H$, which corresponds to the misspecification of the model --- even in the limit, it is not guaranteed that we can recover $\beta$.
        \item We only control the error in the $\Psi$-seminorm, so if $\Psi$ is not injective, even if $V_\infty$ is dense in $V$ and $H$, we only recover $\beta$ up to an element of the kernel of $\Psi$.
        \item We do not assume source conditions on $\beta$, just the integrability condition \eqref{eq:assumption-S-beta-fourth-moment}.
        \item We regularise in the $V$-norm, whereas $\beta$ is in $H$ only, as in oversmoothing penalty approaches \cite{Natterer1984,HofmannMathe2018,Mathe2025} and the misspecified setting in \cite[Section~7.6.5]{Bach2024}.
        \item The sample covariance operator is not almost surely well-defined as an operator on $H$, but we apply it to the difference of an element of $V$ and $\beta\in H$.
        \item In contrast to the functional linear regression literature, we prefer to work in an abstract Hilbert space setting, without referring to a specific RKHS or $L^2$ space setup.
    \end{enumerate}
    Therefore, even though the general methodology of our proof is well understood, we feel that there is value in providing it in full detail below.
    This also provides further insight into the contributions to the error, and how, under additional assumptions, it could be possible to prove a rate of convergence, as in \cite[Propositions~7.6 and 7.8]{Bach2024}.
\end{remark}
\begin{remark}
    Note that, following similar approaches in \cite{Fallahgoul2025,Salmon2026}, the linear setup also covers nonlinear models of the type \eqref{eq:basic-return-forecasting-relationship}.

    More specifically, assume the nonlinear model setup from Remark~\ref{rem:random-features} and \eqref{eq:nonlinear-RKHS}.
    Then, if $k$ is a kernel on $\mathcal{X}$ and $\beta$ is contained in the reproducing kernel Hilbert space $H_k$ generated by $k$, we have $\beta(x)=\langle \beta,\Phi(x)\rangle_{H_k}$ for all $x\in\mathcal{X}$, where $\Phi\colon\mathcal{X}\to H_k$ is the canonical feature map (see \cite[Lemma~4.19]{SteinwartChristmann2008}).
    It follows that we can rewrite \eqref{eq:nonlinear-RKHS} as
    \begin{equation}
        \label{eq:RKHS-formulation}
        R_{t+1}=\langle \beta,\tilde{S}_t\rangle_{H_k}+\epsilon_{t+1},
    \end{equation}
    where $\tilde{S}_t:=\Phi(\xi_t)$ for $t=1,\dots,T$.
    The random feature approach (see \cite{RahimiRecht2007} and Remark~\ref{rem:random-features}) then corresponds to defining the subspaces $V_P$ as the linear span of randomly chosen elements of $H_k$, and we see that we can approximate the true solution $\beta$ if $\bigcup_P V_P$ is dense in $H_k$.

    In this setup, $\Psi$ is trace class if and only if 
    \begin{equation}
        \label{eq:kernel-square-integrable}
        \int_\mathcal{X} k(x,x)\dd\nu(x)<\infty,
    \end{equation}
    see \cite{MuandetFukumizuSriperumbudurSchoelkopf2017}.
    If this is the case, we can choose $V=H=H_k$ and obtain standard ridge regression without oversmoothing.

    Consider now the model \eqref{eq:nonlinear-RKHS}, but assume only $\beta\in L^2(\nu)$.
    If $k$ is a kernel satisfying \eqref{eq:kernel-square-integrable}, then by \cite[Theorem~8]{HeinBousquet2004}, $H_k$ is continuously embedded into $L^2(\nu)$.
    Assume further that $H_k$ is dense in $L^2(\nu)$, see \cite{Steinwart2001,FukumizuGrettonSunSchoelkopf2007,FukumizuGrettonSchoelkopfSriperumbudur2008,FukumizuGrettonLanckrietSchoelkopfSriperumbudur2009}.
    We cannot apply \eqref{eq:RKHS-formulation} directly as $\langle\beta,\tilde{S}\rangle_{H_k}$ is a priori not well-defined when $\beta \in L^2(\nu)\setminus H_k$.
    However, we can proceed as follows.
    Denote the expectation under $\nu$ by $\mathbb{E}$.
    For $\gamma,\delta\in H_k$, we note (see \cite[equation (7.18)]{Bach2024})
    \begin{alignat}{2}
        \mathbb{E}[\langle\gamma,\tilde{S}\rangle_{H_k}\langle\delta,\tilde{S}\rangle_{H_k}]
        &=\mathbb{E}[\langle\gamma,\Phi(\xi)\rangle_{H_k}\langle\delta,\Phi(\xi)\rangle_{H_k}]
        =\mathbb{E}[\gamma(\xi)\delta(\xi)] \notag \\
        &=\langle\gamma,\delta\rangle_{L^2(\nu)}.
    \end{alignat}
    Observe that the right hand side is well-defined also if $\gamma$ and $\delta$ are only in $L^2(\nu)$.
    Hence, we can obtain a generalised random variable (cylindrical probability measure) $S$ on $L^2(\nu)$ from $\tilde{S}$ by
    \begin{equation}
        \langle v,\tilde{S}\rangle_{H_k} = \langle v, S\rangle_{L^2(\nu)} \quad\text{for all $v\in H_k$},
    \end{equation}
    and rewrite \eqref{eq:RKHS-formulation} as
    \begin{equation}
        \label{eq:RKHS-formulation-L2}
        R_{t+1}=\langle \beta,S_t\rangle_{L^2(\nu)}+\epsilon_{t+1}.
    \end{equation}
    The covariance operator of $S$ in $L^2(\nu)$ is the identity, hence its trace is infinite unless $\nu$ has finite support.
    In contrast, the covariance operator in $H_k$ is trace class due to \eqref{eq:kernel-square-integrable}.
    Thus, if we assume in addition $\int_{\mathcal{X}}k(x,x)^2\dd\nu(x)<\infty$,
    \begin{alignat}{2}
        \mathbb{E}[\lVert S\rVert_{H_k^*}^4]
        &=\mathbb{E}\left[\sup_{v\in H_k: \lVert v\rVert_{H_k}\le 1}\langle v,S\rangle_{L^2(\nu)}^4\right]
        =\mathbb{E}\left[\sup_{v\in H_k: \lVert v\rVert_{H_k}\le 1}\langle v,\tilde{S}\rangle_{H_k}^4\right] \notag \\
        &=\mathbb{E}\left[\sup_{v\in H_k: \lVert v\rVert_{H_k}\le 1}v(\xi)^4\right]
        =\mathbb{E}[k(\xi,\xi)^2] \notag \\
        &=\int_{\mathcal{X}}k(x,x)^2\dd \nu(x)
        <\infty,
    \end{alignat}
    where we applied that the norm of the evaluation functional at $x$ is $\sqrt{k(x,x)}$ (see \cite[Section~4.2]{SteinwartChristmann2008}).
    Also, if we assume $\beta\in L^4(\nu)$, then
    \begin{alignat}{2}
        \mathbb{E}[\langle\beta,S\rangle_{L^2(\nu)}^4]
        =\mathbb{E}[\beta(\xi)^4]
        <\infty.
    \end{alignat}
    This matches the setting of Theorem~\ref{thm:ridge-Psi-norm-subspace-convergence} with $V:=H_k$ and $H:=L^2(\nu)$.

    If we assume that $\beta=\zeta\beta_0$ with $\zeta>0$, and $\lvert\beta_0(x)\rvert\le c$ for all $x\in\mathcal{X}$, then condition \eqref{eq:assumption-Sv-Sbeta0-squared-moment} is satisfied as
    \begin{alignat}{2}
        \mathbb{E}[\langle S,v\rangle^2\langle S,\beta_0\rangle^2]
        =\mathbb{E}[v(\xi)^2\beta_0(\xi)^2]
        \le c^2\mathbb{E}[v(\xi)^2]
        = c^2\lVert v\rVert_{L^2(\nu)}^2.
    \end{alignat}
    Hence, for bounded $\beta_0$, the assumptions of Lemma~\ref{lem:Sharpe-cosine-similarity-low-snr} are satisfied, and also $\beta_0\in L^4(\nu)$.
\end{remark}
\begin{remark}
    Another way to handle nonlinear models is used in \cite{CaponnettoDeVito2007}, which only assumes a stochastic coupling between the input and output through a probability distribution $\rho$.
\end{remark}

Given that the Sharpe ratio in our class of models is directly related to the approximation in the $\Psi$-seminorm, Theorem~\ref{thm:ridge-Psi-norm-subspace-convergence} allows us to obtain the optimal Sharpe ratio in the limit in probability.
We have two variants of this result, one for the Gaussian case and one for the low signal-to-noise ratio limit.
\begin{corollary}[Gaussian case]
    \label{cor:ridge-Sharpe-optimality-Gaussian}
    Assume the setup of Theorem~\ref{thm:ridge-Psi-norm-subspace-convergence}.
    Further, assume that $S$ is Gaussian.

    Then,
    \begin{equation}
        \lim_{T\to\infty}\SR(\hat{\beta}_{T,z_T,P_T})=\sup_{\gamma\in V_\infty}\SR(\gamma)
        \quad\text{in probability.}
    \end{equation}
    In particular, no other linear approximation methodology taking values in the closure of $V_\infty$ can produce a better Sharpe ratio than the one obtained in the limit in probability of the proposed ridge regression methodology.
\end{corollary}
\begin{corollary}[Low signal-to-noise ratio limit]
    \label{cor:ridge-Sharpe-optimality-low-snr}
    Assume the setup of Theorem~\ref{thm:ridge-Psi-norm-subspace-convergence}.
    Further, assume that $\beta=\zeta\beta_0$ for $\zeta>0$ and that there exists a constant $c$ such that
    \begin{equation}
        \mathbb{E}[\langle S,v\rangle^2\langle S,\beta_0\rangle^2]\le c\lvert v\rvert_\Psi^2 \quad\text{for all $v\in H$.}
    \end{equation}

    Then,
    \begin{equation}
        \lim_{T\to\infty}\zeta^{-1}\SR(\hat{\beta}_{T,z_T,P_T})=\zeta^{-1}\sup_{\gamma\in V_\infty}\SR(\gamma) + O(\zeta^2)
        \quad\text{in probability.}
    \end{equation}
    In particular, up to a term vanishing as $\zeta$ goes to zero, no other linear approximation methodology taking values in the closure of $V_\infty$ can produce a better Sharpe ratio than the one obtained in the limit in probability of the proposed ridge regression methodology.
\end{corollary}

The main tool to prove the above results is the following estimate, which is also of separate interest as it provides further insight into the main contributors to the error.
We define the deterministic auxiliary target function
\begin{equation}
    \label{eq:definition-tilde-J}
    \tilde{J}_z(\gamma):=z\lVert\gamma\rVert_V^2+\lvert\gamma-\beta\rvert_\Psi^2.
\end{equation}
\begin{theorem}
    \label{thm:general-subspace-estimate}
    Assume that $S$ and $\beta$ satisfy the moment conditions \eqref{eq:assumption-S-Vstar-fourth-moment} and \eqref{eq:assumption-S-beta-fourth-moment}.
    Let $\tilde{V}\subset V$ be a closed subspace.
    Denote the unique minimiser of $\hat{J}_{T,z}$ over $\tilde{V}$ by $\hat{\beta}_{T,z}$.
    Then, there exists a constant $c$ independent of $T$, $z$ and $\tilde{V}$ such that
    \begin{equation}
        \mathbb{E}[\lvert\hat{\beta}_{T,z}-\beta\rvert_\Psi^2]
        \le \inf_{\gamma\in\tilde{V}}\tilde{J}_z(\gamma) + c(z^{-1}+z^{-1/2})T^{-1/2} + cz^{-2}T^{-1}.
    \end{equation}
\end{theorem}

\subsection{Proofs}
We shall require multiple lemmas to prove Theorem~\ref{thm:general-subspace-estimate}.
First, set
\begin{equation}
    \hat{e}_T:=\frac{1}{T}\cdot\sum_{t=1}^{T}\epsilon_{t+1}S_t,
\end{equation}
and for fixed $v,w\in H$, define
\begin{equation}
    \hat{\psi}_{T,v,w}:=\frac{1}{T}\cdot\sum_{t=1}^{T}\langle S_t,v\rangle \langle S_t,w\rangle.
\end{equation}
Observe that $\hat{e}_T$ is not guaranteed to be in $H$, but $\hat{e}_T\in V^*$ almost surely.
Further, $(v,w)\mapsto\hat{\psi}_{T,v,w}$ is not guaranteed to almost surely define a function on $H\times H$.
However, 
\begin{equation}
    \hat{d}_T\colon V\to\mathbb{R}, \gamma\mapsto\hat{d}_T(\gamma):=\hat{\psi}_{T,\gamma-\beta,\gamma-\beta},
\end{equation}
is well-defined almost surely, as we can choose a single null set given $\beta$, and $S_t\in V^*$ almost surely.
Also,
\begin{equation}
    \mathbb{E}[\hat{\psi}_{T,v,w}]=\langle v,w\rangle_\Psi\quad\text{for all $v,w\in H$}
\end{equation}
and
\begin{equation}
    \label{eq:d-hat-expectation}
    \mathbb{E}[\hat{d}_T(\gamma)]=\lvert\gamma-\beta\rvert_\Psi^2\quad\text{for all $\gamma\in V$.}
\end{equation}

Below, we shall fix a closed subspace $\tilde{V}\subset V$ as in Theorem~\ref{thm:general-subspace-estimate}.
Denote by $\bar{\beta}$ the unique minimiser over $\tilde{V}$ of
\begin{equation}
    \bar{J}_z(\gamma):=z\lVert\gamma\rVert_V^2+\hat{d}_T(\gamma).
\end{equation}

\begin{lemma}
    \label{lem:d-hat-tilde-J-bound}
    We have
    \begin{equation}
        \mathbb{E}[\hat{d}_T(\bar{\beta})] \le \inf_{\gamma\in\tilde{V}}\tilde{J}_z(\gamma),
    \end{equation}
    where $\tilde{J}_z$ is defined in \eqref{eq:definition-tilde-J}.
\end{lemma}
\begin{proof}
    As $\bar{\beta}$ is the minimiser of $\bar{J}_z$ over $\tilde{V}$, we have for every $\gamma\in\tilde{V}$ that
    \begin{equation}
        \hat{d}_T(\bar{\beta})\le\bar{J}_z(\bar{\beta})\le\bar{J}_z(\gamma).
    \end{equation}
    Taking expectations, we get
    \begin{alignat}{2}
        \mathbb{E}[\hat{d}_T(\bar{\beta})]
        &\le\mathbb{E}[\bar{J}_z(\gamma)]
        =z\lVert\gamma\rVert_V^2+\mathbb{E}[\hat{d}_T(\gamma)]
        =z\lVert\gamma\rVert_V^2+\lvert\gamma-\beta\rvert_\Psi^2 \notag \\
        &=\tilde{J}_z(\gamma).
    \end{alignat}
    As this relationship holds for every $\gamma\in\tilde{V}$, the result follows.
\end{proof}

\begin{lemma}
    \label{lem:beta-bar-V-norm-moments}
    There exists a constant $c$ independent of $T$ such that
    \begin{equation}
        \mathbb{E}[\lVert\bar{\beta}\rVert_V^4] \le cz^{-2}.
    \end{equation}
    Further,
    \begin{equation}
        \mathbb{E}[\lVert\bar{\beta}\rVert_V^2] \le z^{-1}\lvert\beta\rvert_\Psi^2.
    \end{equation}
\end{lemma}
\begin{proof}
    As $\bar{\beta}$ is the minimiser of $\bar{J}_z$ over $\tilde{V}$, we have
    \begin{equation}
        z\lVert\bar{\beta}\rVert_V^2\le\bar{J}_z(\bar{\beta})\le\bar{J}_z(0)=\hat{d}_T(0).
    \end{equation}
    Squaring and taking expectations,
    \begin{alignat}{2}
        z^2\mathbb{E}[\lVert\bar{\beta}\rVert_V^4]\le\mathbb{E}[\hat{d}_T(0)^2].
    \end{alignat}
    By assumption \eqref{eq:assumption-S-beta-fourth-moment}, $\mathbb{E}[\langle\beta,S_t\rangle^4]\le c<\infty$ for some $c$ independent of $t$, hence
    \begin{alignat}{2}
        \mathbb{E}[\hat{d}_T(0)^2]
        =\frac{1}{T^2}\sum_{s,t=1}^{T}\mathbb{E}[\langle\beta,S_s\rangle^2\langle\beta,S_t\rangle^2]
        \le c,
    \end{alignat}
    which yields the first claim.

    The second claim follows similarly using \eqref{eq:d-hat-expectation}.
\end{proof}

\begin{lemma}
    \label{lem:sample-covariance-operator-norm-convergence}
    Define $\hat{C}_T$ by
    \begin{equation}
        \langle\hat{C}_Tv,w\rangle_V
        =\hat{\psi}_{T,v,w}
        =\frac{1}{T}\cdot \sum_{t=1}^{T}\langle S_t,v\rangle\langle S_t,w\rangle
        \quad\text{for all $v$, $w\in V$}.
    \end{equation}
    Then $\hat{C}_T$ is almost surely a well-defined operator in $L(V)$, and there exists a constant $c$ independent of $T$ such that
    \begin{equation}
        \mathbb{E}[\lVert\hat{C}_T-C\rVert_{L(V)}^2]^{1/2}\le cT^{-1/2}.
    \end{equation}
\end{lemma}
\begin{proof}
    Let $J\colon V\to V^*$ be the Riesz isomorphism, i.e.,
    \begin{equation}
        \langle v,w\rangle_V=\langle v, Jw\rangle \quad\text{for all $v,w\in V$}.
    \end{equation}
    Then,
    \begin{equation}
        \langle\hat{C}_T v,w\rangle_V
        =\frac{1}{T}\sum_{t=1}^{T}\langle J^{-1}S_t,v\rangle_V \langle J^{-1}S_t,w\rangle_V,
    \end{equation}
    i.e.,
    \begin{equation}
        \hat{C}_T v
        =\frac{1}{T}\sum_{t=1}^{T}\langle J^{-1}S_t,v\rangle_V J^{-1}S_t,
    \end{equation}
    and in particular we can interpret $J^{-1}S_t$ as a well-defined random variable with values in $V$.
    Further, by \eqref{eq:assumption-S-Vstar-fourth-moment},
    \begin{equation}
        \mathbb{E}[\lVert J^{-1}S_t\rVert_V^4]
        =\mathbb{E}[\lVert S_t\rVert_{V^*}^4]
        <\infty.
    \end{equation}

    Hence, we can apply \cite[Theorem~2.5]{HorvathKokoszka2012} (see also \cite[Theorem~4.1]{Bosq2000}, and \cite[Corollary~2]{KoltchinskiiLounici2017} for the Gaussian case) to $J^{-1}S_t$.
    This yields the claim as the Hilbert-Schmidt norm is stronger than the operator norm.
\end{proof}
\begin{lemma}
    \label{lem:psi-hat-convergence}
    There exists a constant $c$ such that for all $T$ and $V$-valued random variables $Y$ with $\mathbb{E}[\lVert Y\rVert_V^4]<\infty$,
    \begin{equation}
        \mathbb{E}[\lvert\langle Y,Y\rangle_\Psi-\hat{\psi}_{T,Y,Y}\rvert]<cT^{-1/2}\mathbb{E}[\lVert Y\rVert_V^4]^{1/2}
    \end{equation}
    and
    \begin{equation}
        \mathbb{E}[\lvert\langle Y,\beta\rangle_\Psi-\hat{\psi}_{T,Y,\beta}\rvert]<cT^{-1/2}\lVert\beta\rVert \mathbb{E}[\lVert Y\rVert_V^2]^{1/2}.
    \end{equation}
    In particular, there exists a constant $c$ independent of $T$ and $Y$ such that
    \begin{equation}
        \lvert\mathbb{E}[\lvert Y-\beta\rvert_\Psi^2-\hat{d}_T(Y)]\rvert<cT^{-1/2}(\mathbb{E}[\lVert Y\rVert_V^2]^{1/2}+\mathbb{E}[\lVert Y\rVert_V^4]^{1/2}).
    \end{equation}
\end{lemma}
\begin{proof}
    Given $Y\in V$, we apply Lemma~\ref{lem:sample-covariance-operator-norm-convergence} and obtain
    \begin{alignat}{2}
        \mathbb{E}[\lvert\langle Y,Y\rangle_\Psi-\hat{\psi}_{T,Y,Y}\rvert]
        &=\mathbb{E}[\lvert \langle(C-\hat{C}_T)Y,Y\rangle_V \rvert]
        \le\mathbb{E}[\lVert C-\hat{C}_T\rVert_{L(V)}\cdot\lVert Y\rVert_V^2] \notag \\
        &\le\mathbb{E}[\lVert C-\hat{C}_T\rVert_{L(V)}^2]^{1/2}\mathbb{E}[\lVert Y\rVert_V^4]^{1/2}
    \end{alignat}
    by the Cauchy-Schwarz inequality, which yields the first claim.

    For the second estimate,
    \begin{alignat}{2}
        \langle Y,\beta\rangle_\Psi-\hat{\psi}_{T,Y,\beta}
        &=\langle\Psi Y,\beta\rangle-\frac{1}{T}\sum_{t=1}^{T}\langle S_t, Y\rangle\langle S_t,\beta\rangle \notag \\
        &=\langle \Psi\beta-\frac{1}{T}\sum_{t=1}^{T}\langle S_t,\beta\rangle S_t,Y\rangle,
    \end{alignat}
    hence by the Cauchy-Schwarz inequality,
    \begin{alignat}{2}
        \mathbb{E}[\lvert\langle Y,\beta\rangle_\Psi-\hat{\psi}_{T,Y,\beta}\rvert]
        &\le \mathbb{E}[\lVert\Psi\beta-\frac{1}{T}\sum_{t=1}^{T}\langle S_t,\beta\rangle S_t\rVert_{V^*}\lVert Y\rVert_V] \notag \\
        &\le \mathbb{E}[\lVert\Psi\beta-\frac{1}{T}\sum_{t=1}^{T}\langle S_t,\beta\rangle S_t\rVert_{V^*}^2]^{1/2}\mathbb{E}[\lVert Y\rVert_V^2]^{1/2}.
    \end{alignat}
    Note that
    \begin{equation}
        \mathbb{E}[\langle S_t,\beta\rangle S_t]=\Psi\beta,
    \end{equation}
    hence as $V^{*}$ is a Hilbert space, by the law of large numbers (see \cite[Theorem~2.3]{HorvathKokoszka2012} and \cite[Theorem~5.1.1]{Chung2000}),
    \begin{equation}
        \mathbb{E}[\lVert\Psi\beta-\frac{1}{T}\sum_{t=1}^{T}\langle S_t,\beta\rangle S_t\rVert_{V^*}^2]^{1/2}\le T^{-1/2}\mathbb{E}[\lVert \Psi\beta-\langle S_1,\beta\rangle S_1 \rVert_{V^*}^2]^{1/2},
    \end{equation}
    which yields the second estimate.

    For the last estimate, combining the first two results with \eqref{eq:d-hat-expectation} allows us to conclude.
\end{proof}

\begin{lemma}
    \label{lem:beta-bar-Psi-bound}
    We have
    \begin{equation}
        \mathbb{E}[\lvert\bar{\beta}-\beta\rvert_\Psi^2]
        \le
        \inf_{\gamma\in\tilde{V}}\tilde{J}_z(\gamma) + c(z^{-1}+z^{-1/2})T^{-1/2}.
    \end{equation}
\end{lemma}
\begin{proof}
    Combining Lemmas~\ref{lem:d-hat-tilde-J-bound}, \ref{lem:beta-bar-V-norm-moments} and \ref{lem:psi-hat-convergence} yields the claim.
\end{proof}

In the following, let $\eta\in\tilde{V}$ be the unique minimiser over $\tilde{V}$ of
\begin{equation}
    \hat{J}^e_z(\gamma):=z\lVert\gamma\rVert_V^2+\hat{\psi}_{T,\gamma,\gamma}-2\langle\hat{e}_T,\gamma\rangle.
\end{equation}
\begin{lemma}
    \label{lem:eta-V-bound}
    There exists a constant $c$ independent of $T$, $z$ and $\tilde{V}$ such that
    \begin{equation}
        \mathbb{E}[\lVert\eta\rVert_V^2] \le cz^{-2}T^{-1}.
    \end{equation}
\end{lemma}
\begin{proof}
    We have
    \begin{alignat}{2}
        z\lVert\eta\rVert_V^2-2\langle\hat{e}_T,\eta\rangle
        \le \hat{J}^e_z(\eta)
        \le \hat{J}^e_z(0)
        =0.
    \end{alignat}
    Hence, as $\hat{e}_T\in V^*$ and $\eta\in \tilde{V}\subset V$,
    \begin{equation}
        z\lVert\eta\rVert_V\le 2\lVert\hat{e}_T\rVert_{V^*}.
    \end{equation}
    Squaring and taking expectations, we obtain
    \begin{equation}
        z^2\mathbb{E}[\lVert\eta\rVert_V^2]\le 4\mathbb{E}[\lVert\hat{e}_T\rVert_{V^*}^2].
    \end{equation}
    By the law of large numbers (see \cite[Theorem~2.3]{HorvathKokoszka2012} and \cite[Theorem~5.1.1]{Chung2000}), there exists a constant $c$ independent of $T$ such that
    \begin{equation}
        \mathbb{E}[\lVert\hat{e}_T\rVert_{V^*}^2] \le cT^{-1},
    \end{equation}
    which yields the claim.
\end{proof}

\begin{lemma}
    \label{lem:eta-Psi-bound}
    There exists a constant $c$ independent of $T$, $z$ and $\tilde{V}$ such that
    \begin{equation}
        \mathbb{E}[\lvert\eta\rvert_\Psi^2] \le cz^{-2}T^{-1}.
    \end{equation}
\end{lemma}
\begin{proof}
    This is an immediate consequence of Lemma~\ref{lem:eta-V-bound}, $\Psi\in L(H)$, and the assumption that $V$ is continuously embedded into $H$.
\end{proof}

\begin{lemma}
    \label{lem:beta-hat-conditional-expectation}
    We have 
    \begin{alignat}{2}
        \mathbb{E}[\hat{\beta}_{T,z}|S_1,\dots,S_T] &=\bar{\beta}, \\
        \hat{\beta}_{T,z}                           &=\bar{\beta}+\eta, \quad\text{and} \\
        \mathbb{E}[\eta|S_1,\dots,S_T]              &=0.
    \end{alignat}
\end{lemma}
\begin{proof}
    For the first claim, note that the first order optimality conditions for $\hat{J}_{T,z}$ imply that for all $v\in\tilde{V}$,
    \begin{equation}
        z\langle\hat{\beta}_{T,z},v\rangle_V+\frac{1}{T}\sum_{t=1}^{T}\langle S_t,\hat{\beta}_{T,z}\rangle \langle S_t,v\rangle = \frac{1}{T}\sum_{t=1}^{T}(\langle S_t,\beta\rangle+\epsilon_{t+1}) \langle S_t,v\rangle.
    \end{equation}
    Taking the conditional expectation with respect to $S_1,\dots,S_T$, we see that the resulting equation
    \begin{alignat}{2}
        z\langle\mathbb{E}[\hat{\beta}_{T,z}|S_1,\dots,S_T],v\rangle_V
        &+\frac{1}{T}\sum_{t=1}^{T}\langle S_t,\mathbb{E}[\hat{\beta}_{T,z}|S_1,\dots,S_T]\rangle \langle S_t,v\rangle \notag \\
        &= \frac{1}{T}\sum_{t=1}^{T}\langle S_t,\beta\rangle \langle S_t,v\rangle
    \end{alignat}
    is equivalent to the first order optimality conditions for $\bar{J}_{z}$, which yields $\mathbb{E}[\hat{\beta}_{T,z}|S_1,\dots,S_T]=\bar{\beta}$.

    The second claim follows from the superposition principle, as the first order optimality conditions for $\hat{J}^e_z$ imply that for all $v\in\tilde{V}$,
    \begin{equation}
        z\langle\eta,v\rangle_V+\frac{1}{T}\sum_{t=1}^{T}\langle S_t,\eta\rangle \langle S_t,v\rangle = \frac{1}{T}\sum_{t=1}^{T}\epsilon_{t+1} \langle S_t,v\rangle.
    \end{equation}

    The last claim follows from the first two claims.
\end{proof}

\begin{proof}[Proof of Theorem~\ref{thm:general-subspace-estimate}]
    From Lemma~\ref{lem:beta-hat-conditional-expectation},
    \begin{alignat}{2}
        \mathbb{E}[\lvert\hat{\beta}_{T,z}-\beta\rvert_\Psi^2]
        &=\mathbb{E}[\lvert\bar{\beta}-\beta\rvert_\Psi^2]+\mathbb{E}[\lvert\eta\rvert_\Psi^2] + 2\mathbb{E}[\langle\bar{\beta}-\beta,\eta\rangle_\Psi] \notag \\
        &=\mathbb{E}[\lvert\bar{\beta}-\beta\rvert_\Psi^2]+\mathbb{E}[\lvert\eta\rvert_\Psi^2],
    \end{alignat}
    as $\bar{\beta}$ is $(S_1,\dots,S_T)$-measurable and hence, using again Lemma~\ref{lem:beta-hat-conditional-expectation},
    \begin{alignat}{2}
        \mathbb{E}[\langle\bar{\beta}-\beta,\eta\rangle_\Psi]
        &=\mathbb{E}[\langle\bar{\beta}-\beta,\mathbb{E}[\eta|S_1,\dots,S_T]\rangle_\Psi]
        =0.
    \end{alignat}
    The claim follows by applying Lemmas~\ref{lem:beta-bar-Psi-bound} and \ref{lem:eta-Psi-bound}.
\end{proof}

\begin{proof}[Proof of Theorem~\ref{thm:ridge-Psi-norm-subspace-convergence}]
    First, note that as $\hat{\beta}_{T,z_T,P_T}\in V_\infty$,
    \begin{equation}
        \label{eq:ridge-Psi-norm-lower-bound}
        \lvert\hat{\beta}_{T,z_T,P_T}-\beta\rvert_\Psi^2\ge \inf_{\gamma\in V_\infty}\lvert\gamma-\beta\rvert_\Psi^2.
    \end{equation}
    Hence, we only have to establish the upper bound for $\lvert\hat{\beta}_{T,z_T,P_T}-\beta\rvert_\Psi^2$.

    Let $(v_P)_P$ be a sequence with $v_P\in V_P$ for all $P$ and
    \begin{equation}
        \lim_{P\to\infty}\lvert v_P-\beta\rvert_\Psi^2=\inf_{\gamma\in V_\infty}\lvert\gamma-\beta\rvert_\Psi^2.
    \end{equation}
    Pick an arbitrary $Q$.
    Then, for all $T$ with $P_T\ge Q$, Theorem~\ref{thm:general-subspace-estimate} yields
    \begin{alignat}{2}
        \mathbb{E}[\lvert\hat{\beta}_{T,z_T,P_T}-\beta\rvert_\Psi^2]
        \le \tilde{J}_{z_T}(v_Q) + c(1+z_T^{1/2})z_T^{-1}T^{-1/2}+cz_T^{-2}T^{-1}.
    \end{alignat}
    With $Q$ and hence $v_Q$ fixed, we take $T\to\infty$, and by the assumptions on $z_T$, we have
    \begin{alignat}{2}
        \limsup_{T\to\infty}\mathbb{E}[\lvert\hat{\beta}_{T,z_T,P_T}-\beta\rvert_\Psi^2]
        &\le \limsup_{T\to\infty}\tilde{J}_{z_T}(v_Q)
        =\limsup_{T\to\infty}z_T\lVert v_Q\rVert_V^2+\lvert v_Q-\beta\rvert_\Psi^2 \notag \\
        &=\lvert v_Q-\beta\rvert_\Psi^2.
    \end{alignat}
    As the left hand side is independent of $Q$, we can take $Q\to\infty$ and obtain
    \begin{alignat}{2}
        \limsup_{T\to\infty}\mathbb{E}[\lvert\hat{\beta}_{T,z_T,P_T}-\beta\rvert_\Psi^2]
        \le\inf_{\gamma\in V_\infty}\lvert \gamma-\beta\rvert_\Psi^2.
    \end{alignat}
    This yields the first claim.

    The second claim follows from \eqref{eq:ridge-Psi-norm-subspace-convergence} and \eqref{eq:ridge-Psi-norm-lower-bound}.
\end{proof}

We saw in Lemmas~\ref{lem:Sharpe-cosine-similarity-Gaussian} and \ref{lem:Sharpe-cosine-similarity-low-snr} that maximising the Sharpe ratio is equivalent to maximising the soft cosine similarity, exactly for Gaussian signals and asymptotically in the low signal-to-noise ratio limit.
The following result links this to finding the projection of $\beta$, which is related to the observations in \cite{Fallahgoul2025}.
\begin{lemma}
    \label{lem:Sharpe-ratio-sup-inf-projection}
    Let $\tilde{H}$ be a subspace of $H$.
    Then,
    \begin{equation}
        \sup_{\gamma\in\tilde{H}}\SoftCosine_\Psi(\beta,\gamma)^2 = 1-\frac{\inf_{\gamma\in\tilde{H}}\lvert\gamma-\beta\rvert_\Psi^2}{\lvert\beta\rvert_\Psi^2}.
    \end{equation}
\end{lemma}
\begin{proof}
    As all terms are taken in the $\Psi$-seminorm, we can complete the factorisation of $H$ by the kernel of $\Psi$ with respect to the $\Psi$-seminorm, which is a norm on this factor space.
    This construction yields a new Hilbert space $\mathcal{H}_\Psi$ with norm $\lvert\cdot\rvert_\Psi$ and scalar product $\langle\cdot,\cdot\rangle_\Psi$.
    
    Let $p$ be the projection of $\beta$ in $\mathcal{H}_\Psi$ onto the closure of the factorisation of $\tilde{H}$ by the kernel of $\Psi$.
    Then for $\gamma\in\tilde{H}$,
    \begin{equation}
        \langle\beta,\gamma\rangle_\Psi^2
        =\langle p,\gamma\rangle_\Psi^2
        \le \lvert p\rvert_\Psi^2 \lvert\gamma\rvert_\Psi^2,
    \end{equation}
    hence
    \begin{equation}
        \SoftCosine_\Psi(\beta,\gamma)^2=\frac{\langle\beta,\gamma\rangle_\Psi^2}{\lvert\beta\rvert_\Psi^2\lvert\gamma\rvert_\Psi^2} \le \frac{\lvert p\rvert_\Psi^2}{\lvert\beta\rvert_\Psi^2},
    \end{equation}
    and we obtain equality by choosing a sequence in $\tilde{H}$ converging to $p$ in $\mathcal{H}_\Psi$.

    Further,
    \begin{equation}
        \inf_{\gamma\in\tilde{H}}\lvert\gamma-\beta\rvert_\Psi^2 = \lvert p-\beta\rvert_\Psi^2.
    \end{equation}
    As $p$ and $\beta-p$ are orthogonal with respect to the $\Psi$-scalar product, we obtain the claim by the Pythagorean theorem.
\end{proof}

\begin{proof}[Proof of Corollary~\ref{cor:ridge-Sharpe-optimality-Gaussian}]
    The limit is an immediate consequence of Lemmas~\ref{lem:Sharpe-cosine-similarity-Gaussian} and \ref{lem:Sharpe-ratio-sup-inf-projection}, together with Theorem~\ref{thm:ridge-Psi-norm-subspace-convergence}.

    The second claim follows as the Sharpe ratio of any linear timing strategy under consideration is almost surely bounded by $\sup_{\gamma\in V_\infty}\SR(\gamma)$.
\end{proof}
\begin{proof}[Proof of Corollary~\ref{cor:ridge-Sharpe-optimality-low-snr}]
    By Lemma~\ref{lem:Sharpe-cosine-similarity-low-snr}, up to an error of order $\zeta^2$, the Sharpe ratio is monotonically increasing in the soft cosine similarity.
    If we plug in $\beta=\zeta\beta_0$, then the decomposition in Lemma~\ref{lem:beta-hat-conditional-expectation} becomes
    \begin{equation}
        \hat{\beta}_{T,z_T,P_T}=\zeta\bar{\beta}_0+\eta,
    \end{equation}
    where $\bar{\beta}_0$ is the minimiser of $\bar{J}_z$ with $\beta$ replaced by $\beta_0$.
    Going through the proofs above, we see that the convergence of $\mathbb{E}[\lvert\hat{\beta}_{T,z_T,P_T}-\beta\rvert_\Psi^2]$ is uniform in $\zeta$ for $\beta$ in a bounded set.
    Hence, Lemma~\ref{lem:Sharpe-ratio-sup-inf-projection} together with Theorem~\ref{thm:ridge-Psi-norm-subspace-convergence} prove the claimed convergence as the soft cosine similarity only depends on the direction and hence is the same for $\beta$ and $\beta_0$.

    Again, the second claim follows as the Sharpe ratio of any linear timing strategy under consideration is almost surely bounded by $\sup_{\gamma\in V_\infty}\SR(\gamma)$.
\end{proof}

\section{Numerical experiments}
\label{sec:numerical-experiments}
We provide results from numerical experiments that are inspired by \cite[Section~5]{KellyMalamud2025}.
We consider the model \eqref{eq:model-infinite-dimension} with $S$ Gaussian, work in the sequence space, $H:=\ell^2$, and assume $\Psi$ is diagonal with eigenvalues $(\lambda_j)_{j\in\mathbb{N}}$.
If $\lambda_j\equiv 1$, i.e., $\Psi$ is the identity, then the signals are white noise in $H$.
We set
\begin{equation}
    V:=\{ v\in\ell^2\colon \sum_{j\in\mathbb{N}} \mu_j v_j^2<\infty \},
\end{equation}
where $(\mu_j)_{j\in\mathbb{N}}$ is a sequence of weights uniformly bounded from below so that $V\subseteq H$, with scalar product $\langle v,w\rangle_V:=\sum_{j\in\mathbb{N}}\mu_j v_j w_j$ and norm $\lVert v\rVert_V:=\sqrt{\sum_{j\in\mathbb{N}}\mu_j v_j^2}$.
Typically, $\mu_j$ will go to infinity so that $V$ is a proper subset of $H$.
In order for the assumptions of Theorem~\ref{thm:ridge-Psi-norm-subspace-convergence} to be satisfied, we require the covariance operator $C\in L(V)$ defined by
\begin{equation}
    \langle Cv,w\rangle_V=\langle\Psi v,w\rangle \quad\text{for all $v,w\in V$}
\end{equation}
to be trace class.
To check this, note that the coordinate vectors $e_j$ for $j\in\mathbb{N}$ are orthonormal in $H$ and orthogonal in $V$ with norm $\lVert e_j\rVert_V=\sqrt{\mu_j}$.
Hence,
\begin{equation}
    \label{eq:trace-C-l2-power-law}
    \Tr C
    =\sum_{j\in\mathbb{N}}\mu_j^{-1}\langle Ce_j,e_j\rangle_V
    =\sum_{j\in\mathbb{N}}\mu_j^{-1}\langle \Psi e_j,e_j\rangle
    =\sum_{j\in\mathbb{N}}\frac{\lambda_j}{\mu_j}.
\end{equation}
Thus, if $\sum_{j\in\mathbb{N}}\lambda_j=\infty$, we need $\mu_j$ to go to infinity.
If they follow power laws with $\lambda_j\propto j^{-a}$ and $\mu_j\propto j^{k}$, then the condition becomes $a+k>1$.

The condition on the coefficients in Theorem~\ref{thm:ridge-Psi-norm-subspace-convergence} is only that $\beta\in\ell^2$, which for a power law $\beta_j\propto j^{-b}$ is equivalent to $2b>1$.
Note that if $a>0$, $\langle\beta,S\rangle$ is a well-defined, square-integrable random variable when $a+2b>1$, in which case $\beta\notin\ell^2$ can still be a valid choice as the $\Psi$-seminorm is strictly weaker than the $H$-norm.
However, we shall not focus further on this case in our experiments as we want to demonstrate that our methodology still applies even when the signal distribution is white noise.

\begin{figure}[htpb]
    \begin{center}
        \resizebox{1.0\textwidth}{!}{%
            \input{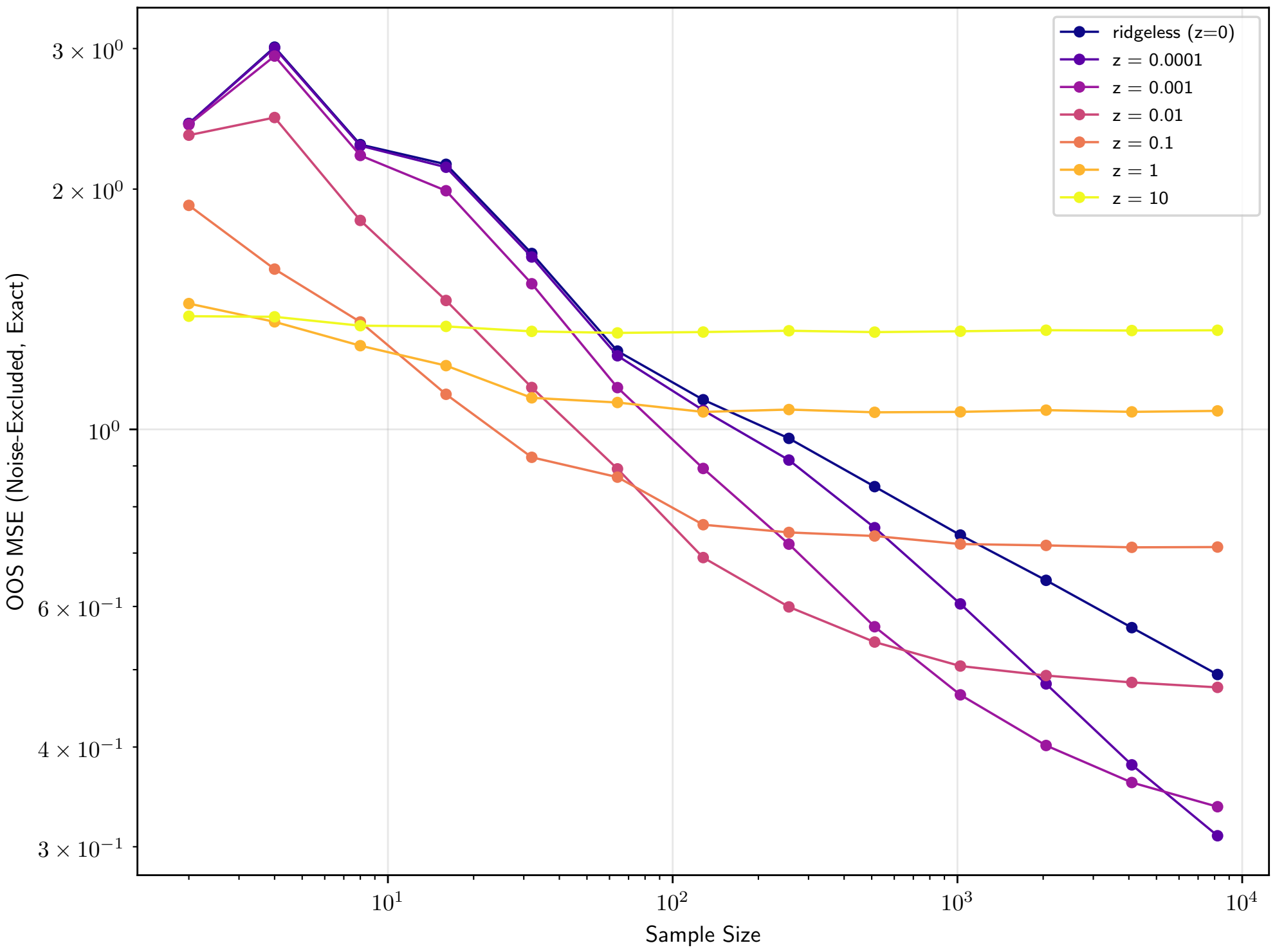}
        }
    \end{center}
    \caption{Excess risk, $\mu_j=j^{1.1}$, $\lambda_j\equiv 1$, $\beta_j=j^{-0.6}$}
    \label{fig:cov0p0_wd0p6_rp1p1}
\end{figure}

We show below several figures supporting our theoretical results.
We generate a single realisation and a single set of samples, and then coarsen it by using only the first $T$ samples and the first $P$ coordinates of the signals.
The standard deviation of the noise is fixed at $\sigma=0.1$.
For an estimator $\hat{\beta}$, we plot the excess risk 
\begin{equation}
    \mathbb{E}[\langle\beta-\hat{\beta},S\rangle^2|S_1,\dots,S_T]=\lvert\beta-\hat{\beta}\rvert_\Psi^2,
\end{equation}
as we know from Lemma~\ref{lem:Sharpe-ratio-sup-inf-projection} that minimising this is equivalent to maximising the Sharpe ratio under our assumptions as the signals are Gaussian.
This also demonstrates the speed of convergence of the coefficients in the $\Psi$-seminorm.
Each curve corresponds to one value of the regularisation parameter $z=10^r$ with $r=-4,\dots,1$, and each dot on a curve corresponds to a number of samples $T=2^s$ and coupled space dimension $P=2T$ (underdetermined regime), where $s$ ranges from $1$ to $13$.
Figure~\ref{fig:cov0p0_wd0p6_rp1p1} shows a typical case for our setup with $a=0$ and $k=1.1$.
In Figure~\ref{fig:cov0p0_wd0p6_rp1}, we consider a case that does not satisfy our requirements as $a=0$ and $k=1$, i.e., the covariance operator on $V$ is not trace class as \eqref{eq:trace-C-l2-power-law} becomes a harmonic series.
Figure~\ref{fig:cov0p0_wd0p6_rp0p5} has $a=0$ and $k=0.5$, an even less regular case.

\begin{figure}[htpb]
    \begin{center}
        \resizebox{1.0\textwidth}{!}{%
            \input{plots/ridge_oos_excess_risk_cov0p0_wd0p6_rp1.pgf}
        }
    \end{center}
    \caption{Excess risk, $\mu_j=j$, $\lambda_j\equiv 1$, $\beta_j=j^{-0.6}$}
    \label{fig:cov0p0_wd0p6_rp1}
\end{figure}
\begin{figure}[htpb]
    \begin{center}
        \resizebox{1.0\textwidth}{!}{%
            \input{plots/ridge_oos_excess_risk_cov0p0_wd0p6_rp0p5.pgf}
        }
    \end{center}
    \caption{Excess risk, $\mu_j=j^{0.5}$, $\lambda_j\equiv 1$, $\beta_j=j^{-0.6}$}
    \label{fig:cov0p0_wd0p6_rp0p5}
\end{figure}

In all cases, we see that no convergence is obtained if we fix the regularisation parameter as the number of samples and the space dimension increase, and that the optimal regularisation parameter for a given number of samples decreases as the number of samples increases.
Interestingly, ridgeless regression ($z=0$), which is not covered by our analysis, appears to converge, even though suitably chosen small but non-zero regularisation parameters are always better.
The selection rule in the ridgeless case is minimising the $V$-norm, which ensures convergence of the ridge estimators to the ridgeless estimator for $z\to0+$.
If we fix a small number of samples, and only consider the leftmost part of the figures, the optimal shrinkage parameter is large.
This is also in line with the numerical experiments in \cite{KellyMalamudZhou2024,KellyMalamud2025}:
Their sample size is small, and the empirically observed optimal shrinkage is large.

We also interpret the limiting cases of the numerical results from \cite[Section~5]{KellyMalamud2025} using our methodology.
We see that we can convert their terminology to ours using $a=\alpha_\lambda$ and $b=\alpha_\lambda\alpha_\beta$.
As they do not regularise in a smoother space, they always have $k=0$.
We state for each case whether the solution is in $H$ ($b>1/2$).
It turns out that we cannot apply our results directly for any of their parameter choices, as that requires $a+k>1$ and $2b>1$.
But we can proceed as follows:
\begin{enumerate}
    \item For case \Romannum{4}, where $\beta\notin\ell^2$ but $\langle\beta,S\rangle\in L^2$, we cannot work in $\ell^2$.
        But we can relax the problem by moving to a bigger space $\ell^2_\omega$.
        We use decaying weights $\omega_j\propto j^{-d}$ with $d=1$.
        In the new space, $S$ is white noise ($d=a$) and $\beta$ is a well-defined element ($d+2b>1$).
        Hence, we can use regularisation and obtain convergence in the usual way.
        Regularising directly in $\ell^2$ is not covered by our methodology, as $a=1$ is not sufficient to yield a trace class operator on $\ell^2$, but any $k>0$ will suffice to satisfy the assumptions of our theory.
    \item For case \Romannum{5}, where $\beta\in\ell^2$, choosing a suitable weight for $V$ will be sufficient.
    \item For the other cases, where $\langle\beta,S\rangle\notin L^2$, no convergence can be obtained as the limit does not yield a well-defined random variable.
        Note that these are exactly the cases that in \cite[Figure~17]{KellyMalamud2025} show the Sharpe ratio not converging to a finite limit as complexity increases, i.e., that behaviour appears to result from the non-existence of a limit.
\end{enumerate}
In particular, we see that if we regularise correctly, our methodology establishes convergence of our numerical scheme for the two cases \Romannum{4} and \Romannum{5} where the infinite-dimensional limit is well-defined.

The results are summarised in Table~\ref{tab:km2025-reinterpreted}, where we align their notation ($\alpha_\lambda$, $\alpha_\beta$) with ours ($a$, $b$) and list the analytical properties.
The meaning of the columns is as follows:
\begin{description}
    \item[$a$:] equal to $\alpha_\lambda$.
    \item [$b$:] equal to $\alpha_\lambda\alpha_\beta$.
    \item [$\beta\in H$:] whether the coefficients in the limit converge to a well-defined element of $H=\ell^2$. Equivalent to $2b>1$.
    \item [$\langle\beta,S\rangle\in L^2$:] whether $\mathbb{E}[\langle\beta,S\rangle^2]<\infty$. Equivalent to $a+2b>1$.
    \item [conv.?:] whether convergence is achievable through regularisation (``reg.'') or relaxation and regularisation (``relax\&reg.''). See above for details.
\end{description}
\begin{table}[htpb]
    \begin{center}
        \begin{tabular}{l|S[table-format=1.1] S[table-format=3.1]|S[table-format=1.1] S[table-format=3.2]|c c c}
               & {$\alpha_\lambda$} & {$\alpha_\beta$} & {$a$} & {$b$} & {$\beta\in H$} & {$\langle\beta,S\rangle\in L^2$} & conv.? \\
            \hline
            \Romannum{1} & 0.0 & 0.0  & 0.0 & 0.0  & no  & no  & no \\
            \Romannum{2} & 0.1 & 0.1  & 0.1 & 0.01 & no  & no  & no \\
            \Romannum{3} & 0.1 & 1.0  & 0.1 & 0.1  & no  & no  & no \\
            \Romannum{4} & 1.0 & 0.1  & 1.0 & 0.1  & no  & yes & relax\&reg. \\
            \Romannum{5} & 0.1 & 10.0 & 0.1 & 1.0  & yes & yes & reg. \\
            \Romannum{6} & 1.0 & -1.0 & 1.0 & -1.0 & no  & no  & no
        \end{tabular}
    \end{center}
    \caption{Classification of numerical results from \cite[Section~5]{KellyMalamud2025}}
    \label{tab:km2025-reinterpreted}
\end{table}

\section{Conclusions}
\label{sec:conclusions}
We have addressed the question of the existence of infinite-dimensional limits in the settings from \cite{KellyMalamudZhou2024,KellyMalamud2025}.
With the assumptions from \cite{KellyMalamudZhou2024}, which force the coefficients to be non-deterministic and independent of the signals, we showed that under a linear nesting condition no limit in probability of the systematic components of the finite-dimensional models can exist.
Hence, it is not clear how the sequence of finite-dimensional models can be understood as increasingly rich approximations of a model of the form \eqref{eq:basic-return-forecasting-relationship}.

With the assumptions from \cite{KellyMalamud2025}, which allow deterministic coefficients, we introduced a model in infinite dimensions motivated by the finite-dimensional models.
This allowed us to prove convergence in probability of the Sharpe ratios of the timing strategies constructed using ridge regression to the supremum of the Sharpe ratio across all timing strategies $\langle\gamma, S\rangle$ with $\gamma$ in the approximation space $V_\infty$, exactly for Gaussian signals and asymptotically in the low signal-to-noise ratio limit.
The number of parameters can grow arbitrarily fast as a function of the number of samples, in contrast to the proportional growth in \cite{KellyMalamudZhou2024}.
Our methodology relies on the regularisation parameter going to zero sufficiently slowly, in line with functional linear regression and in contrast to \cite[Propositions~3~and~6]{KellyMalamudZhou2024}.

There are natural extensions of our analysis.
It would be interesting to obtain rates of convergence jointly in $P$, $z$ and $T$.
It should be possible to obtain these as in \cite{CaponnettoDeVito2007,HallHorowitz2007,Bach2024}, at least if the coefficients satisfy a source condition.
Understanding the exact relationship between smoothness of the coefficients and the rate of convergence would allow a more precise choice of space dimension and regularisation parameter given a fixed number of samples.
It would also be relevant to understand how to choose the space $V$ when the coefficients are only in $H$, and how this choice impacts the rate of convergence.
The non-Gaussian case could also be analysed further to see what happens when the signal-to-noise ratio is not low, and whether and how timing strategies improving over the optimal Sharpe ratio of the low signal-to-noise ratio limit can be constructed.
Finally, given that our numerical results seem to imply convergence in the ridgeless limit and in cases where the covariance operator is not trace class on $V$, it would be interesting to see whether the analysis can be expanded to cover those cases as well.

\section*{Acknowledgements}
The author thanks Andreas S\o jmark for fruitful discussions and comments on an earlier version of the paper.

Use of AI:
AI has been used for literature research, constructing and verifying proofs, reviewing drafts, and writing the code for the numerical experiments.
The entire text was written by the author alone.

\bibliography{mybib}
\bibliographystyle{plain}

\end{document}